\documentclass{aa}

\usepackage{graphicx}
\usepackage{txfonts}
\usepackage{lipsum}
\usepackage{subcaption}         
\usepackage{lscape}             
\usepackage{placeins}           
\usepackage{xcolor}
\usepackage{wasysym}

\begin{document}

\def\mrpd{\hbox{mrad\,d$^{-1}$}}
\def\rpd{\hbox{rad\,d$^{-1}$}}
\def\gpcps{\hbox{g\,cm$^{-1}$\,s$^{-2}$}}
\def\chisq{\hbox{$\chi^2$}}
\def\delchisq{\hbox{$\Delta \chi^2$}}
\def\chisqr{\hbox{$\chi^2_{\rm r}$}}
\def\msun{\hbox{${\rm M}_{\odot}$}}
\def\rjup{\hbox{${\rm R}_{\rm Jup}$}}
\def\mjup{\hbox{${\rm M}_{\rm Jup}$}}
\def\me{\hbox{${\rm M}_{\oplus}$}}
\def\re{\hbox{${\rm R}_{\oplus}$}}
\def\mspy{\hbox{${\rm M}_{\odot}$\,yr$^{-1}$}}
\def\msw{\hbox{$\dot {\rm M}_{\odot}$}}
\def\rsun{\hbox{${\rm R}_{\odot}$}}
\def\lsun{\hbox{${\rm L}_{\odot}$}}
\def\rcor{\hbox{$r_{\rm c}$}}
\def\rmag{\hbox{$r_{\rm m}$}}
\def\mstar{\hbox{$M_{\star}$}}
\def\rstar{\hbox{$R_{\star}$}}
\def\lstar{\hbox{$L_{\star}$}}
\def\teff{\hbox{$T_{\rm eff}$}}
\def\logg{\hbox{$\log g$}}
\def\sn{\hbox{S/N}}
\def\vD{\hbox{$v_{\rm D}$}}
\def\vrad{\hbox{$v_{\rm rad}$}}
\def\vesc{\hbox{$v_{\rm esc}$}}
\def\vraw{\hbox{$v_{\rm raw}$}}
\def\vfilt{\hbox{$v_{\rm fil}$}}
\def\verr{\hbox{$\sigma_{\rm RV}$}}
\def\ms{\hbox{m\,s$^{-1}$}}
\def\kmsss{\hbox{km$^2$\,s$^{-2}$}}
\def\epcc{\hbox{erg\,cm$^{-3}$}}
\def\eps{\hbox{erg\,s$^{-1}$}}
\def\epspcs{\hbox{erg\,s$^{-1}$\,cm$^{-2}$}}
\def\kms{\hbox{km\,s$^{-1}$}}
\def\cmss{\hbox{cm\,s$^{-2}$}}
\def\gpcc{\hbox{g\,cm$^{-3}$}}
\def\vsini{\hbox{$v \sin i$}}
\def\vesini{\hbox{$v_{\rm e}\sin(i)$}}
\def\pcc{\hbox{cm$^{-3}$}}
\def\ppx{\hbox{pxl$^{-1}$}}
\def\ptt{\hbox{$10^{-4} I_{\rm c}$}}
\def\mV{\hbox{$m_{\rm V}$}}
\def\V{\hbox{${\rm V}$}}
\def\BmV{\hbox{${\rm B-V}$}}
\def\VmRj{\hbox{${\rm V-R_{\rm J}}$}}
\def\VmIj{\hbox{${\rm V-I_{\rm J}}$}}
\def\AV{\hbox{$A_{\rm V}$}}
\def\els{\hbox{$e^-$}}
\def\mic{\hbox{$\mu$m}}
\def\em{\it}
\def\emr{}
\def\Bl{\hbox{$B_{\rm \ell}$}}
\def\Bd{\hbox{$B_{\rm d}$}}
\def\Bo{\hbox{$B_{\rm o}$}}
\def\arcsec{\hbox{$^{\prime\prime}$}}
\def\degr{\hbox{$^\circ$}}
\def\ta{\hbox{$t_{\rm A}$}}
\def\vinf{\hbox{$v_{\infty}$}}
\def\Mdot{\hbox{$\dot{M}$}}
\def\rdot{\hbox{$\dot{\rstar}$}}
\def\omeq{\hbox{$\Omega_{\rm eq}$}}
\def\dom{\hbox{$d\Omega$}}
\def\Porb{\hbox{$P_{\rm orb}$}}
\def\Prot{\hbox{$P_{\rm rot}$}}
\def\tconj{\hbox{BJD$_{\rm t}$}}

\def\Ip{\hbox{$I_{\rm p}$}}
\def\Vp{\hbox{$V_{\rm p}$}}
\def\Ipq{\hbox{$I_{\rm p,q}$}}
\def\Ipm{\hbox{$I_{\rm p,m}$}}
\def\Vpm{\hbox{$V_{\rm p,m}$}}

\def\Ie{\hbox{$I_{\rm e}$}}
\def\Ve{\hbox{$V_{\rm e}$}}
\def\Ik{\hbox{$I_{\rm k}$}}
\def\Ikq{\hbox{$I_{\rm k,q}$}}
\def\Ikm{\hbox{$I_{\rm k,m}$}}
\def\Ia{\hbox{$I_{\rm a}$}}
\def\Iaq{\hbox{$I_{\rm a,q}$}}
\def\Iam{\hbox{$I_{\rm a,m}$}}
\def\Vk{\hbox{$V_{\rm k}$}}
\def\Vkm{\hbox{$V_{\rm k,m}$}}
\def\Va{\hbox{$V_{\rm a}$}}
\def\Vam{\hbox{$V_{\rm a,m}$}}

\newcommand{\caii}{\hbox{Ca$\;${\sc ii}}}
\newcommand{\cai}{\hbox{Ca$\;${\sc i}}}
\newcommand{\tii}{\hbox{Ti$\;${\sc i}}}
\newcommand{\foxi}{\hbox{[O$\;${\sc i}]}}
\newcommand{\fei}{\hbox{Fe$\;${\sc i}}}
\newcommand{\oxi}{\hbox{O$\;${\sc i}}}
\newcommand{\feii}{\hbox{Fe$\;${\sc ii}}}
\newcommand{\feiif}{\hbox{[Fe$\;${\sc ii}]}}
\newcommand{\htw}{\hbox{H$_2$}}
\newcommand{\hei}{\hbox{He$\;${\sc i}}}
\newcommand{\mhei}{\hbox{He$\;${\sc i}}$^*$}
\newcommand{\hal}{\hbox{H${\alpha}$}}
\newcommand{\hbe}{\hbox{H${\beta}$}}
\newcommand{\pab}{\hbox{Pa${\beta}$}}
\newcommand{\brg}{\hbox{Br${\gamma}$}}
\newcommand{\irstr}{IRAS\,04125+2902}
\renewcommand\makeLineNumber{}


\title{Magnetic field, accretion, and planet of the youngest known transiting-planet host \irstr} 
\titlerunning{Magnetic field, accretion, and planet of the T~Tauri star \irstr} 

\author{J.-F.~Donati\inst{\ref{irap}\thanks{Corresponding author:jean-francois.donati@cnrs.fr}}
   \and E.~Gaidos\inst{\ref{hawaii},\ref{vienna}}
   \and P.\,I.~Cristofari\inst{\ref{gottingen}}
   \and L.~Arnold\inst{\ref{cfht}}
   \and S.\,H.\,P.~Alencar\inst{\ref{bh}} 
   \and J.~Bouvier\inst{\ref{ipag}}
   \and \'A.~K\'osp\'al\inst{\ref{ko}}
   \and M.~Audard\inst{\ref{gen}}
   \and the SPIRou science team
}

\institute{ Universit\'e de Toulouse, CNRS, IRAP, 14 avenue Belin, 31400 Toulouse, France \label{irap}
       \and Department of Earth Sciences, University of Hawai'i at M\={a}noa, Honolulu, Hawai'i 96822, USA \label{hawaii}
       \and Institute for Astrophysics, University of Vienna, 1180 Vienna, Austria \label{vienna}
       \and Institut f\"ur Astrophysik und Geophysik, Georg-August-Universit\"at, Friedrich Hund Platz 1, 37077 G\"ottingen, Germany \label{gottingen}
       \and Canada-France-Hawaii Telescope, 65-1238 Mamalahoa Hwy, Kamuela, HI 96743, USA \label{cfht}
       \and Departamento de F\'{\i}sica -- ICEx -- UFMG, Av. Ant\^onio Carlos, 6627, 30270-901 Belo Horizonte, MG, Brazil \label{bh}
       \and Universit\'e Grenoble Alpes, CNRS, IPAG, 38000 Grenoble, France \label{ipag}
       \and Konkoly Observatory, HUN-REN Research Centre for Astronomy and Earth Sciences, MTA Centre of Excellence, Konkoly-Thege Mikl\'os \'ut 15-17, 1121 Budapest, Hungary \label{ko}
       \and Department of Astronomy, University of Geneva, Chemin Pegasi 51, 1290 Versoix, Switzerland  \label{gen} 
}

\date{Submitted 05 November 2026 / Accepted dd December 2026} 

\abstract{ We present a new study of the planet-hosting T~Tauri star \irstr\ from SPIRou spectra collected at the CFHT, extending our previous data over one
season and including a transit of the close-in planet.  Following a detailed spectral modeling with {\tt ZeeTurbo}, we investigated the longitudinal field
probing the large-scale magnetic field of \irstr\ and the differential temperature sensitive to surface spots, and characterized how their rotational modulation
evolved over our 524-d campaign.  With ZDI, we reconstructed the large-scale magnetic field of \irstr\ from LSD unpolarized and circularly-polarized profiles
derived from the SPIRou spectra, and found it to be mostly consisting of a 1.2~kG dipole inclined at 10\degr\ to the rotation axis, while the small-scale field
reached 1.5~kG.  RVs inferred from a LBL analysis of the SPIRou spectra mostly reflected stellar activity, causing the planet signature to remain undetected
with a mass upper limit of 0.11~\mjup.  The planet transit observation indicated a planet radius of $1.37\pm0.11$~\rjup\ and thus an upper limit on the planet
bulk density of $0.043\pm0.010$~\gpcc, suggesting that \irstr~b is likely a young inflated Neptune rather than a hot Saturn.  During the transit, we detected
\mhei\ $\lambda$1083.3\,nm excess red-shifted absorption following ingress, but the stellar variability and limited baseline prevented us from unambiguously
attributing it to the planet atmosphere.  We also found that \irstr\ is in propeller mode with a mass-accretion rate lower than $10^{-11.3}$~\mspy\ and a
magnetospheric radius larger that the corotation radius at which the Keplerian period in the disk equals the stellar rotation period.  {\emr This propeller mode
may account for the observed variability in the blue wing of \mhei\ probing the conical disk wind, but not for the unusually slow rotation rate of \irstr.}  }


\maketitle



\section{Introduction}
\label{sec:int}

During star formation, the collapse of the molecular cloud and conservation of angular momentum (AM) leads to the formation of a circumstellar accretion disk
around a young stellar object \citep{Fischer23}.  This disk contains the material from which planets eventually form, and evolves by accretion, AM transport,
dust growth, dispersal, and planet-disk interactions \citep{Baruteau14,Drazkowska23}.  The early pre-main-sequence (PMS) phase is therefore critical for
understanding how the physical properties of stars and their planetary systems are established.  T~Tauri stars (TTSs), and in particular classical TTSs (cTTSs)
which still accrete material from their circumstellar disks, provide a unique observational laboratory.  Being more accessible than  the younger Class-0-1
protostars, still enshrouded in a dust envelope obscuring them at optical and near infrared (nIR) wavelengths, cTTSs are sufficiently evolved to be studied in
detail while still retaining many of the physical conditions that characterized the birth of the Solar System \citep{Bouvier07}.

Magnetic fields are key to these processes \citep{Pudritz07,Tsukamoto23}.  Large-scale stellar magnetic fields mediate the exchange of mass and AM between the
star and its inner accretion disk \citep{Bouvier14}.  They can drive stellar winds and other outflows, influencing the star's rotation \citep{Frank14}.  Stellar
fields are also involved in flaring and heating of the corona, powering the high-energy radiation that erodes the primordial atmospheres of any close-in
planets. Finally, the stellar field can directly interact with the field of a close-in planet \citep{Strugarek2025}.   Measuring the strength and topology of
magnetic fields in TTSs, especially those with known close-in planets, is therefore essential for understanding the coupled evolution of young stellar objects
and their planets. 

\irstr\ is the youngest star (and only cTTS) hosting a known Jupiter-size (but not necessarily Jupiter-mass) transiting planet \citep{Espaillat15,Barber24,Barber25}. 
{\emr With an estimated age of $\sim$3~Myr, this member of the Taurus star-forming region is indeed much younger than the well-studied multi-transiting-planet hosts 
V1298~Tau and AU~Mic, both aged $\sim$20~Myr \citep[e.g.,][]{Mamajek14,Livingston26}.}  \irstr hosts a disk or ring spanning 20--60\,au that is highly
inclined with respect to the 8.83-d orbit of the transiting planet as well as the orbit of a distant companion star (at 635~au).  \irstr\ lacks excess emission
at wavelengths <10~\mic, and thus a significant inner dust disk, and its ultraviolet and \hal\ emission are consistent with that of non-accreting TTSs, but do
not exclude accretion at a rate $\lesssim$$10^{-10}$~\mspy\ \citep{Espaillat15}.  Our previous study of \irstr\ 
revealed both red- and blue-shifted absorption in the \mhei\ $\lambda$1083.3\,nm triplet of metastable neutral helium\footnote{The asterisk indicates that the
absorption line originates from an excited, metastable electronic state (\(2\,^3\text{S}_1\)) rather than the atom's true ground state (\(1\,^1\text{S}_0\))}
indicative of variable accretion flows and a disk wind, respectively, confirming the presence of a inner gas disk and the cTTS status of \irstr.     

Besides its transiting planet, \irstr\ is also remarkable because of its 11.3-d rotation period, much longer than that of nearly all other Taurus TTSs.  Any
connection with the close-in planet is unknown, but depends on the planet's unknown mass.  If the planet is a progenitor of rare hot Jupiters, its presence may
have influenced stellar rotation (e.g., through tides).  On the other hand, if the planet is a progenitor of more abundant sub-Neptunes and super-Earths, its
detection around a slow-rotating star could be a selection effect brought about by the concomitant reduced magnetic activity and lower photometric noise.  Our
previous work placed a 99\% confidence level upper limit of $\sim$0.24~\mjup\ on its mass \citep{Donati25b}, which is still unsatisfyingly permissive of a
Saturn-mass object.

In this paper, we present our new monitoring study of \irstr\ with SPIRou, the nIR spectropolarimeter and high-precision velocimeter mounted at the 3.6m
Canada-France-Hawaii Telescope (CFHT), expanding upon the initial analysis we performed on a small data set.  We start by detailing in Sect.~\ref{sec:obs} the
expanded data set, then briefly revise the parameters of \irstr\ in Sect.~\ref{sec:str}, and assess the level of rotational modulation in two key magnetic
activity proxies (Sect.~\ref{sec:mag}).  We then outline the magnetic analysis using Zeeman-Doppler imaging (ZDI) in Sect.~\ref{sec:zdi}, carry out a radial
velocity (RV) study in Sect.~\ref{sec:rvs}, and investigate accretion processes in Sect.~\ref{sec:act}.  We conclude the paper by summarizing our main results
in Sect.~\ref{sec:sum}.

\section{Observations and data reduction}
\label{sec:obs}

SPIRou records both unpolarized and polarized stellar spectra over the 0.95--2.50~\mic\ wavelength range at a resolving power of 70\,000 in a single exposure.
As in our previous study \citep{Donati25b}, we analyzed the unpolarized (Stokes $I$) and circularly polarized (Stokes $V$) spectra.  Polarimetric observations
were obtained as sequences of four sub-exposures, each acquired with a different azimuthal orientation of the Fresnel-rhomb retarders in the SPIRou polarimetric
module.  This observing strategy minimizes instrumental polarization systematics \citep{Donati97b}.  Each sequence produces a Stokes $I$ spectrum, a Stokes $V$
spectrum, and a diagnostic null-polarization spectrum ($N$), which is used to identify potential instrumental or data-reduction artifacts.

In addition to the 42 SPIRou polarization sequences obtained in our previous study \citep{Donati25b}, 40 of which were retained for analysis, we acquired 46
additional sequences through two PI programs in 2025B (RUNIDs 25BF24 and 25BH86; PIs J.-F.~Donati and E.~Gaidos) and the PLANETS Large Programs with SPIRou at
CFHT in 2026A (RUNID 26AP45; PI J.-F.~Donati).  These observations were obtained between 2025 November~02 and 2026 April~01, typically at a rate of one
polarimetric sequence per night whenever weather conditions permitted.  The spectrum obtained on 2026 March~03 was discarded because poor weather resulted in an
insufficient signal-to-noise ratio (S/N), leaving 45 additional sequences suitable for analysis.  Program 25BH86 specifically targeted the planetary transit on
2025 December~03, on which 10 consecutive sequences were obtained.  The resulting dataset comprises 85 usable spectra, with $H$-band S/Ns per detector pixel
ranging from 89 to 169 (median 143). The complete observing log, spanning 524~d, is provided in Table~\ref{tab:log}. Rotational phases and cycle numbers were
computed assuming a rotation period \Prot\ of 11.33~d (Sect.~\ref{sec:mag}), counting from a reference barycentric Julian date of 2\,460\,608.0 as in
\citet{Donati25b}.  

All spectra were reduced using \texttt{Libre ESpRIT}, the ESPaDOnS reduction pipeline optimized for spectropolarimetric observations and adapted for use with
SPIRou \citep{Donati20}.  The reduced spectra were subsequently analyzed using least-squares deconvolution (LSD; \citealt{Donati97b}), with a line mask
generated from the VALD-3 database \citep{Ryabchikova15} adopting atmospheric parameters appropriate for \irstr\ ($\teff=3750$~K, $\logg=4.0$;
Sect.~\ref{sec:str}).  The mask includes only atomic lines with depths exceeding 10\% of the continuum intensity $I_c$, resulting in approximately 1500 lines,
with a mean wavelength of 1750~nm and an effective Land\'e factor of 1.2.  The resulting Stokes $V$ LSD profiles have noise levels, $\sigma_V$, between 3.7 and
8.2 (median 4.5) in units of $10^{-4}\,I_c$.  Clear Zeeman signatures are detected in most observations, with an average peak-to-peak amplitude of 0.22\%.

The corresponding longitudinal magnetic field, $\Bl$, defined as the line-of-sight component of the magnetic field averaged over the visible stellar hemisphere,
was computed from the LSD Stokes $I$ and $V$ profiles \citep{Donati97b}, by integrating over an interval of $\pm$25~\kms, adequate for \irstr. Assuming $\Bl=0$
results in a reduced chi-square $\chisqr=39$, indicating a highly significant magnetic detection. Applying the same analysis to the polarization check $N$
yields $\chisqr=1.20$, which confirms the absence of spurious polarization.

We also processed the SPIRou data using the latest version of \texttt{APERO} (v0.7.295), the SPIRou reduction pipeline \citep{Cook22} optimized for high RV
precision and accurate telluric-line correction.  The resulting spectra were corrected for residual spectrograph drifts using the simultaneous Fabry-P\'erot
reference spectrum \citep{Donati20} and subsequently analyzed with the line-by-line (LBL) technique \citep[v0.65;][]{Artigau22}.  This approach yields nightly
RVs as well as differential temperature measurements, $dT$, inferred from variations in the relative depths of spectral lines with respect to their median
profiles \citep[][in which $dT$ is called $dTemp$]{Artigau24}. In addition, we extracted RVs from individual sub-exposures obtained during the planet transit on
2025 December~03 (Sect.~\ref{sec:rvs}), allowing us to maximize the temporal resolution of the RV measurements for this event.

\section{Host star properties}
\label{sec:str}

We revisited and revised the fundamental parameters of \irstr\ \citep[following previous work by][]{Lopez-Valdivia21, Barber24}.  We used {\tt ZeeTurbo} to
analyze our median SPIRou spectrum  \citep{Cristofari23}, yielding the effective temperature \teff, the logarithmic surface gravity \logg, the line-of-sight
projected equatorial rotation velocity \vsini\ (where $i$ is the inclination of the rotation axis to the line of sight), veiling of spectral lines due to
accretion $r$, the average small-scale magnetic field <$B$> inferred from the Zeeman broadening of magnetically-sensitive lines, and the relative areas of the
visible stellar disk covered by fields of 0, 2, and 4~kG fields (denoted $a_0$, $a_2$, and $a_4$).  We found $\teff=3850\pm50$~K, $\logg=3.96\pm0.10$~dex (with
$g$ in \cmss), $\vsini=7.2\pm0.5$~\kms, and $r=0.10\pm0.05$ throughout the spectrum.  For the small-scale field, we obtained <$B$>~$=1.65\pm0.10$~kG, with
$a_0=0.27\pm0.02$, $a_2=0.63\pm0.02$, and $a_4=0.10\pm0.01$ (Fig.~\ref{fig:spc} for the fit to the $K$-band spectrum).  Our values agree well with those of
\citet[][$\teff=3723\pm125$~K, $\logg=3.87\pm0.22$~dex, $\vsini=8.2\pm2.0$~\kms, $r=0.12\pm0.04$, and <$B$>~$=1.36\pm0.32$~kG]{Lopez-Valdivia21}.  

From \vsini\ and \Prot, we inferred a stellar radius $\rstar=1.64\pm0.11$~\rsun\ assuming $i=80$\degr\ (Sects.~\ref{sec:mag} and \ref{sec:zdi}). This is
consistent with the $J$ and $H$ magnitudes of \irstr\ (10.71 and 9.76), the Gaia distance \citep[$d=159.6\pm0.5$~pc;][]{Gaia26}, the $J$-band bolometric
correction associated with \teff\ \citep[$1.67\pm0.02$;][]{Pecaut13}, the extinction coefficient $A_J=0.70\pm0.05$ implied by $E(J-H)=0.28\pm0.02$ \citep[given
the expected $J-H$ of 0.67 associated with \teff;][]{Pecaut13} and consistent with $A_V=2.7\pm0.2$ \citep{Espaillat15,Barber24}, and an additional dimming of
$0.2\pm0.1$~mag typical to spotted low-mass stars such as \irstr.  This implies an absolute bolometric magnitude of $5.46\pm0.20$, a logarithmic luminosity with
respect to the Sun $\log \lstar/\lsun=-0.29\pm0.08$ for \irstr, and thus a radius of $\rstar=1.60\pm0.08$~\rsun\ given \teff.  We further checked that the
SPHEREx spectra of \irstr\ are consistent with the BT-Settl model of \citet{Allard12} corresponding to our stellar parameters and $A_V=2.7$, confirming that
there is no IR excess from the disk up to at least 5~\mic. 

Coupled with \logg, the derived radius yields a mass of $\mstar=0.85\pm0.12$~\msun.  The mass and radius are significantly larger than the values
($\mstar=0.60\pm0.06$~\msun\ and $\rstar=1.34\pm0.04$~\rsun) inferred from \teff\ and \logg\ using the PMS evolutionary tracks of \citet{Baraffe15} or the
non-magnetic tracks of \citet{Feiden16}.    They are, however, consistent with values $\mstar=0.81\pm0.05$~\msun\ (and $\rstar=1.56\pm0.05$~\rsun) from the
latest magnetic PMS tracks of \citet{Feiden16}.  These magnetic models predict an age of $4.1\pm0.3$~Myr , somewhat older than the estimated age of
$2.50\pm0.35$~Myr for the N4-North Taurus sub-cluster of which \irstr\ is a member \citep{Krolikowski21}.  

The final parameters used for this study are listed in Table~\ref{tab:par}.  The derived mass and radius are slightly larger (though still consistent within
errors) than those of \citet[][i.e., $\rstar=1.45\pm0.10$~\rsun, $\mstar=0.70\pm0.04$~\msun]{Barber24}, implying that the transiting planet and its orbital
semi-major axis is larger.

\begin{table}[t!]
\caption{Parameters of \irstr.}
\centering
\resizebox{\linewidth}{!}{
\begin{tabular}{lcl}
\hline
\hline
Parameter & Value & Comment \\ 
\hline
$d$ (pc)         & $159.6\pm0.5$   & \citet{Gaia26}    \\
\teff\ (K)       & $3850\pm50$     & measured with {\tt ZeeTurbo} \\
\logg\ (\cmss)   & $3.96\pm0.10$   & measured with {\tt ZeeTurbo} \\
<$B$> (kG)       & $1.65\pm0.10$   & measured with {\tt ZeeTurbo} \\
\mstar\ (\msun)  & $0.85\pm0.12$   &  \\
\rstar\ (\rsun)  & $1.60\pm0.08$   &  \\
\Prot\ (d)       & $11.33\pm0.02$  & GPR fit to \Bl, $dT$, and RVs \\
\vsini\ (\kms)   & $7.2\pm0.5$     & measured with {\tt ZeeTurbo} \\
\vsini\ (\kms)   & 7.0             & used for ZDI (from \Prot, \rstar, and $i$) \\ 
$i$ (\degr)      & 80              & used for ZDI   \\
\hline
\end{tabular}}
\tablefoot{All values are from this study except otherwise mentioned.} 
\label{tab:par}
\end{table}

\section{Time variation of the magnetic field and differential temperature}
\label{sec:mag}

\begin{figure*}[ht!]
\centerline{\includegraphics[scale=0.6,angle=-90]{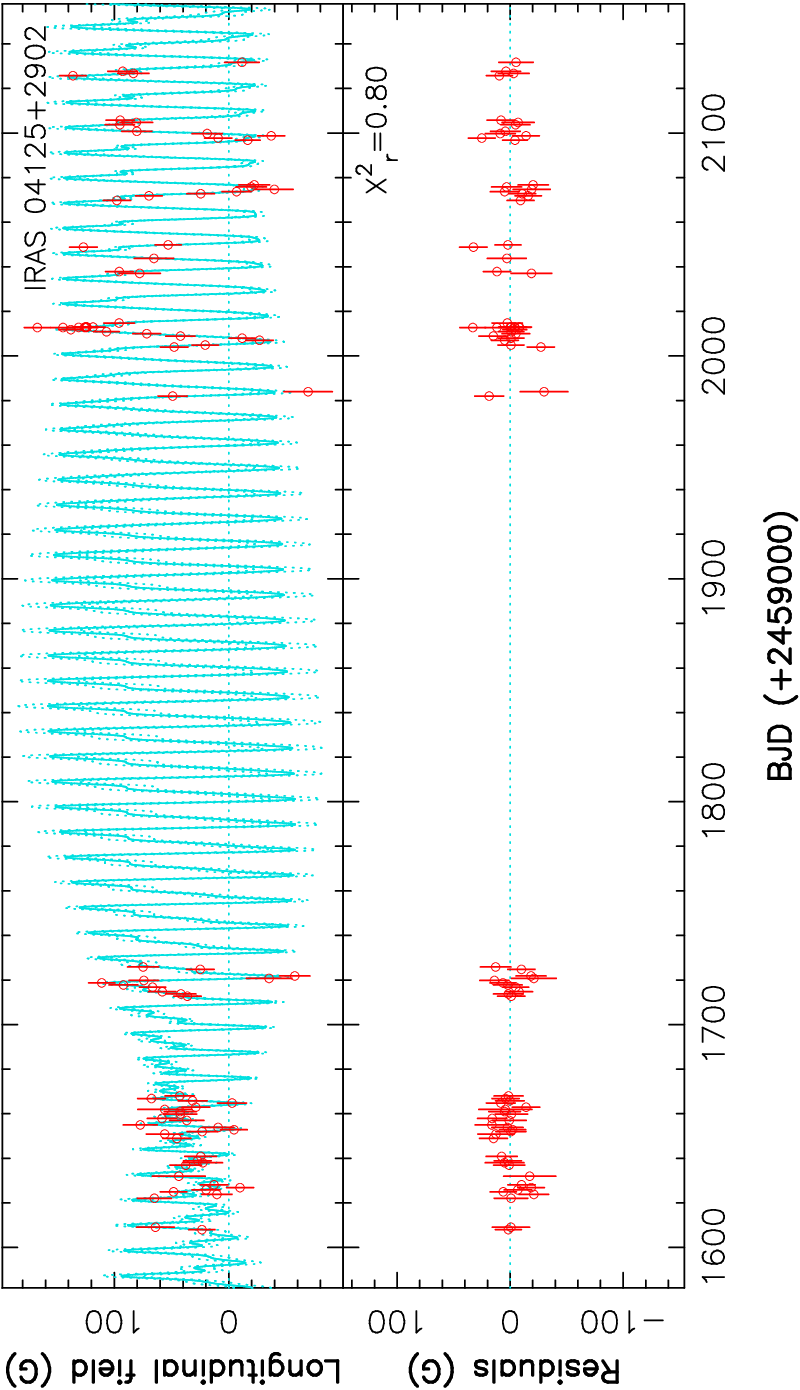}\vspace{3mm}}
\centerline{\includegraphics[scale=0.6,angle=-90]{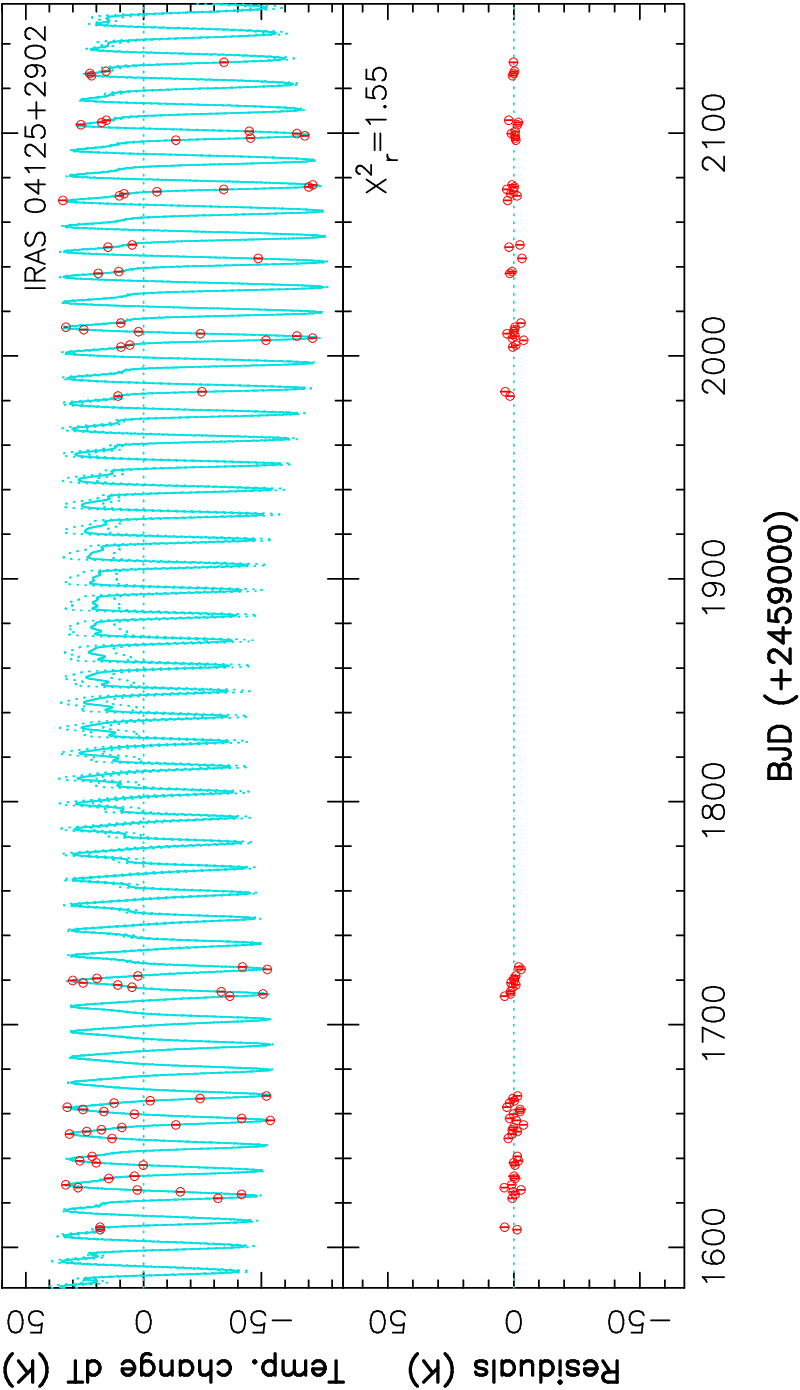}}
\caption[]{QP GPR fit (full cyan lines) to the \Bl\ (top panel) or $dT$ (bottom panel) measurements (red dots), with corresponding 68\% confidence intervals (dotted cyan lines).
The residuals, shown in the bottom plots, have respective rms of 11.3~G and 1.59~K corresponding to \chisqr\ of 0.80 and 1.55.  The three blocks of data correspond to 2024, 2025, and 2026.} 
\label{fig:gpbt}
\end{figure*}

We found that \Bl\ ranged from -69 to 167~G over our observation baseline, compared to a median uncertainty of 12.3~G, while $dT$ varied from $-72$ to 34~K,
with a median error of 1.3~K.  Both quantities exhibit clear rotational modulation (Fig.~\ref{fig:gpbt}).  The amplitude of the \Bl\ modulation increased from
one observing season to the next, most notably between late 2024 and early 2025, reaching 230~G in early 2026.  Because of this we analyzed the two data subsets
from the first season separately to investigate the evolution of the large-scale magnetic field over a shorter timescale.  In contrast, the modulation amplitude
of $dT$ varies much less over the same period, as expected since $dT$ tends to strongly correlate with the average small-scale magnetic field
\citep{Cristofari25} and is less sensitive than \Bl\ to changes in the magnetic topology.

To further quantify this variation, we arranged \Bl\ values in a vector denoted $y$ and applied Gaussian process regression \citep[GPR;][]{Haywood14,Rajpaul15},
employing the following quasi-periodic (QP) covariance function, adequate for rotating magnetic stars \citep{Donati23b}: \begin{eqnarray} c(t,t') = \theta_1^2
\exp \left( -\frac{(t-t')^2}{2 \theta_3^2} -\frac{\sin^2 \left( \frac{\pi (t-t')}{\theta_2} \right)}{2 \theta_4^2} \right) \label{eq:covar} \end{eqnarray} where
$\theta_1$ is the amplitude (in G) of the Gaussian process (GP), $\theta_2$ is its recurrence period (measuring \Prot), $\theta_3$ is the evolution timescale on
which the \Bl\ curve changes shape (in d), and $\theta_4$ is a smoothing parameter controlling the amount of harmonic complexity.  A fifth hyperparameter,
$\theta_5$, describes the excess of uncorrelated noise in \Bl.  This ensures that the QP GPR fit can diagnose cases where the standard error bars are
underestimated and reach the solution with the highest likelihood, $\mathcal{L}$, defined by \begin{eqnarray} 2 \log \mathcal{L} = -n \log(2\pi) -
\log|C+\Sigma+S| - y^T (C+\Sigma+S)^{-1} y \label{eq:llik} \end{eqnarray} where $C$ is the covariance matrix for all observing epochs; $\Sigma$ is the diagonal
variance matrix associated with $y$; $S=\theta_5^2 J$ is the contribution of the additional white noise, with $J$ the identity matrix; and $n$ is the number of
data points.  We modeled $dT$ in the same way.  The marginal logarithmic likelihood, $\log \mathcal{L}_M$, was computed following \citet{Chib01}.  We explored
the hyperparameter space using a Markov chain Monte Carlo (MCMC) process to derive posterior distributions and associated uncertainties for all parameters. The
MCMC and GPR modeling tools were the same as those employed in our previous studies \citep[e.g.,][]{Donati23}.  We used a single-chain Metropolis-Hastings
algorithm, running for a few times $10^5$ steps, with the first few $10^4$ steps discarded as burn-in.  Convergence was assessed through autocorrelation
analysis, ensuring that both the burn-in and sampling phases were substantially longer than the autocorrelation lengths of all parameters.  

The GPR fits obtained for \Bl\ and $dT$ are shown in Fig.~\ref{fig:gpbt}, while the corresponding optimal GPR hyperparameters are reported in
Table~\ref{tab:gpbt}. The rotation periods inferred from \Bl\ and $dT$ are in good agreement, yielding $11.33\pm0.02$~d, consistent with our previous estimate
\citep{Donati25c} but with improved precision.  The rotation periods we derived from \Bl\ and $dT$ are consistent with those inferred from long-term photometric
data acquired with ASAS-SN, ATLAS, and ZTF (using  the same MCMC+GPR approach), which range from 11.31 to 11.36~d with error bars of 0.01--0.04~d depending on
the band and the series.  The photometric modulation derived from these data also agrees in phase with that inferred from $dT$, but with a semi-amplitude about
twice a large ($\sim$60~mmag), as expected at these shorter wavelengths.  The timescales for the modulation of the amplitude of \Bl\ and $dT$ are also both
close to 130~d.

\begin{table}[t!]
\caption{MCMC GPR modeling of the \Bl\ and $dT$ curves of \irstr.}
\centering
\resizebox{\linewidth}{!}{
\begin{tabular}{lccl}
\hline
\hline
Parameter   & Symbol & Value & Prior   \\
\hline
\Bl &&&\\
GP amplitude (G)     & $\theta_1$  & $58.2\pm12.5$    & mod Jeffreys ($\sigma_{\Bl}$) \\
Rec.\ period (d)     & $\theta_2$  & $11.337\pm0.034$ & Gaussian (11.3, 0.5) \\
Evol.\ timescale (d) & $\theta_3$  & $133\pm32$       & log Gaussian ($\log$ 130, $\log$ 2.0) \\
Smoothing            & $\theta_4$  & $0.43\pm0.07$    & Uniform  (0, 3)    \\
White noise (G)      & $\theta_5$  & $6.6\pm3.3$      & mod Jeffreys ($\sigma_{\Bl}$) \\
Rms (G)              &             & 11.3             & \\
$\chisqr$            &             & 0.80             & \\
\hline
$dT$ &&&\\
GP amplitude (K)     & $\theta_1$  & $31\pm7$         & mod Jeffreys ($\sigma_{dT}$) \\
Rec.\ period (d)     & $\theta_2$  & $11.333\pm0.023$ & Gaussian (11.3, 0.5) \\
Evol.\ timescale (d) & $\theta_3$  & $131\pm21$       & log Gaussian ($\log$ 130, $\log$ 2.0) \\
Smoothing            & $\theta_4$  & $0.56\pm0.09$    & Uniform  (0, 3)    \\
White noise (K)      & $\theta_5$  & $1.9\pm0.4$      & mod Jeffreys ($\sigma_{dT}$) \\
Rms (K)              &             & 1.59             & \\
$\chisqr$            &             & 1.55             & \\
\hline 
\end{tabular}}
\tablefoot{For each hyperparameter, we list the fitted value along with the corresponding error bar and the assumed prior.  The knee of the modified Jeffreys prior is set to
the median error of \Bl\ (12.3~G) and $dT$ (1.34~K). } 
\label{tab:gpbt}
\end{table}

\section{ZDI modeling of the magnetic field and brightness distribution}
\label{sec:zdi}

We used ZDI to model the LSD Stokes $I$ and $V$ profiles of \irstr, assuming that their rotationally modulated shapes arise from brightness and magnetic
features distributed across the stellar surface. Given the observed evolution in magnetic topology between observing seasons (Sec. \ref{sec:mag}), we considered
three subsets corresponding to spectra collected in 2024, early 2025, and late 2025 \& 2026.  We additionally used relative photometric light curves at SPIRou
wavelengths derived from the $dT$ measurements, converting $dT$ variations (inferred from veiling-corrected spectra) into brightness fluctuations via the Planck
function (at \teff).  These light curves were included as additional constraints in the ZDI inversion, together with the LSD Stokes $I$ and $V$ profiles.
Compared with contemporaneous photometry from facilities such as TESS, the $dT$-based light curves offer the dual advantage of probing the same wavelength range
as the SPIRou observations, and of being less affected by accretion-related variability.  The simultaneous modeling of the LSD Stokes $I$ and $V$ profiles
enables ZDI to account for Zeeman broadening, preventing a substantial underestimation of the reconstructed magnetic strength \citep[e.g.,][]{Donati25b}.  We
set the inclination angle of the rotation axis to the line of sight to $i=80$\degr\ (to limit mirroring between hemispheres in the inversion process) and
\vsini\ to 7.0~\kms\ (Table~\ref{tab:par}).  To ensure consistency across all epochs, we re-applied ZDI to the previous subsets, using the updated stellar and
modeling parameters.

ZDI initializes the inversion process with null magnetic images and unspotted brightness maps.  Assuming solid-body rotation, the code iteratively adjusts both
surface distributions, exploring the parameter space using a conjugate-gradient algorithm.  At each iteration, synthetic Stokes profiles generated from the
current maps are compared with the observations, and the process is continued until a prescribed level of agreement, quantified by a target \chisqr, is reached.
The stellar surface is discretized into 5000 grid cells, each characterized by a local surface brightness relative to the quiet photosphere.  The magnetic field
is described by a spherical-harmonic (SH) expansion following the formalism of \citet{Donati06b}, with the revised implementation of \citet{Lehmann22} and
\citet{Finociety22}. The poloidal and toroidal components are parameterized by three sets of complex SH coefficients: $\alpha_{\ell,m}$ and $\beta_{\ell,m}$ for
the poloidal field, and $\gamma_{\ell,m}$ for the toroidal field, where $\ell$ and $m$ denote the degree and order of the corresponding SH mode. For \irstr, the
expansion is truncated at $\ell=5$, appropriate for its moderate \vsini\ (of 7~\kms).  Because the inversion problem is intrinsically ill-posed, regularization
is required to select a unique solution.  ZDI identifies, among all solutions reproducing the observations at the prescribed \chisqr, the one with the minimum
information content, or equivalently, maximum entropy, following the prescription of \citet{Skilling84}.  

\begin{figure*}[ht!] 
\flushleft{\large \hspace{4.0cm}2024\hspace{4.5cm}2025\hspace{4.5cm}2026\vspace{-4mm}}
\center{\includegraphics[scale=0.28,angle=-90]{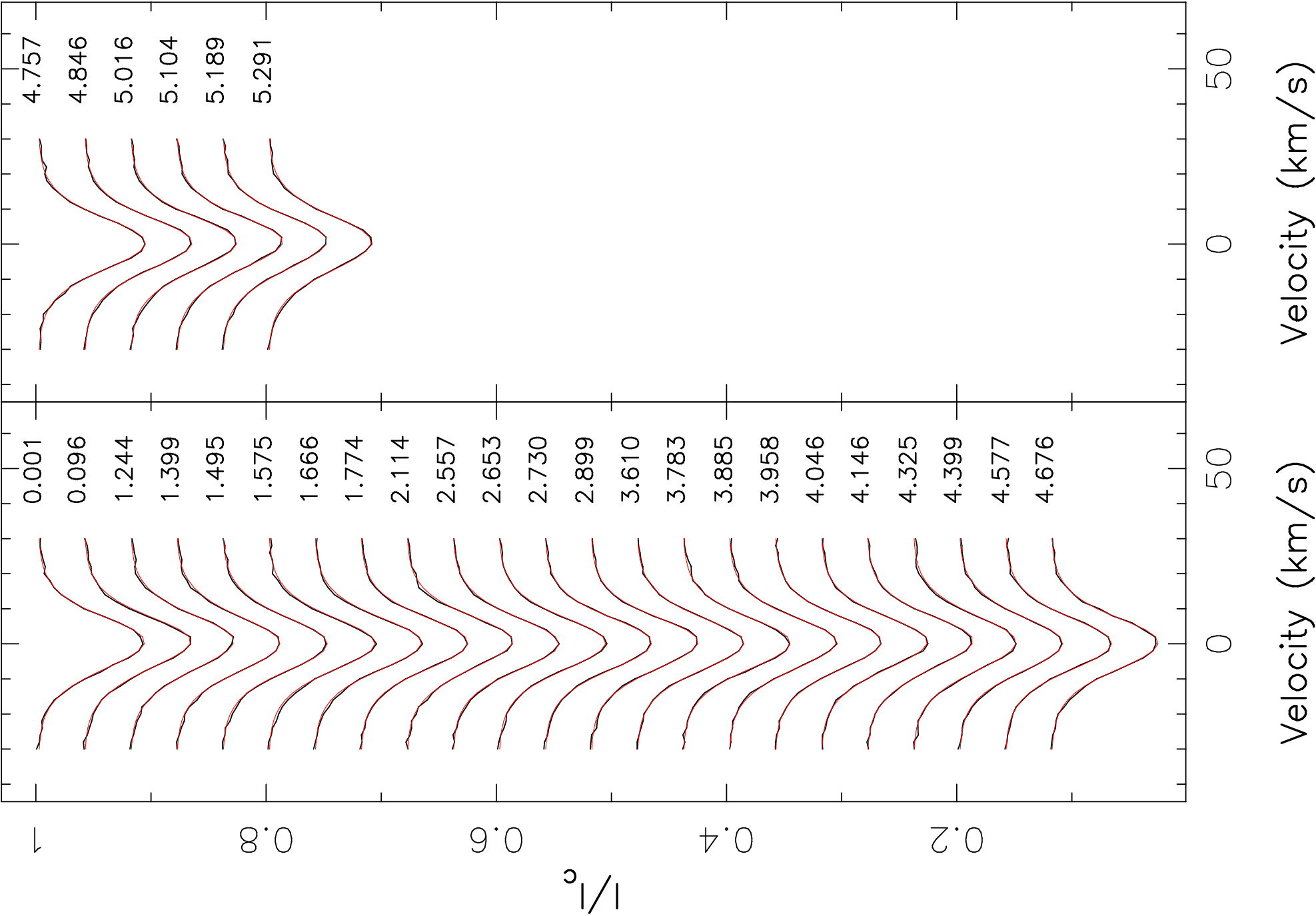}\hspace{2mm}\includegraphics[scale=0.28,angle=-90]{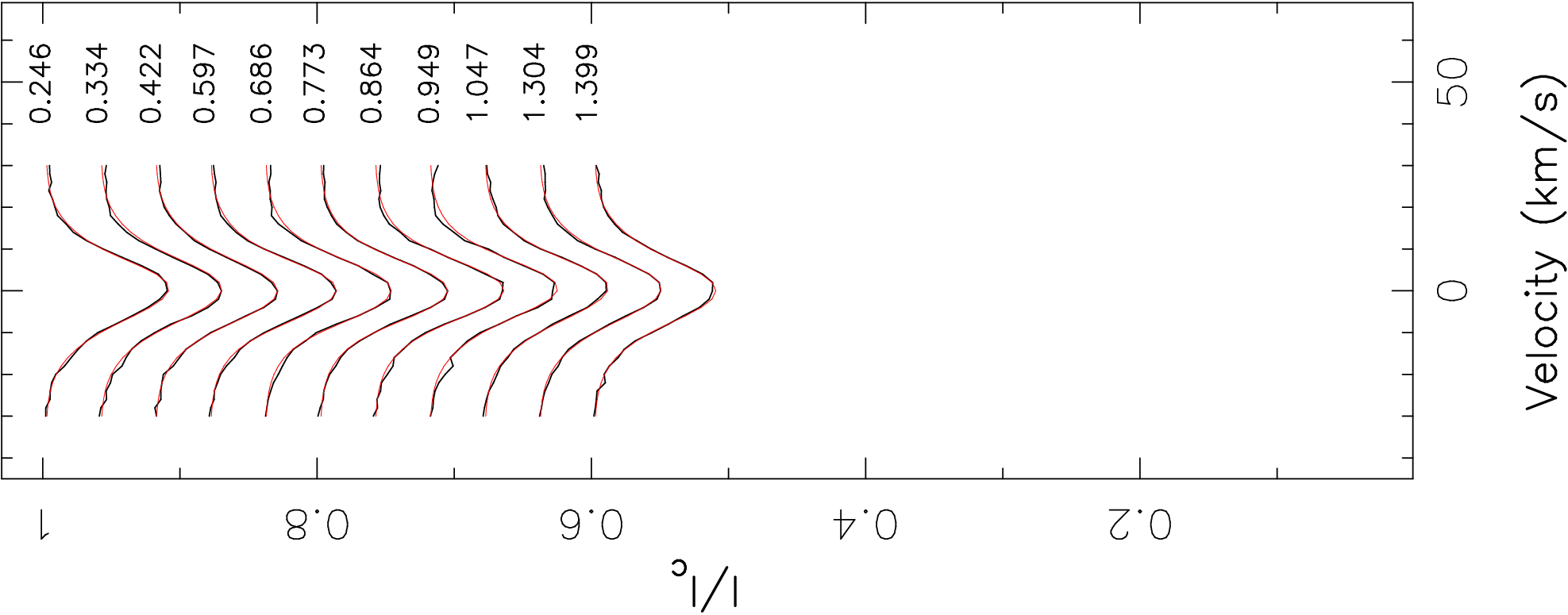}\hspace{2mm}\includegraphics[scale=0.28,angle=-90]{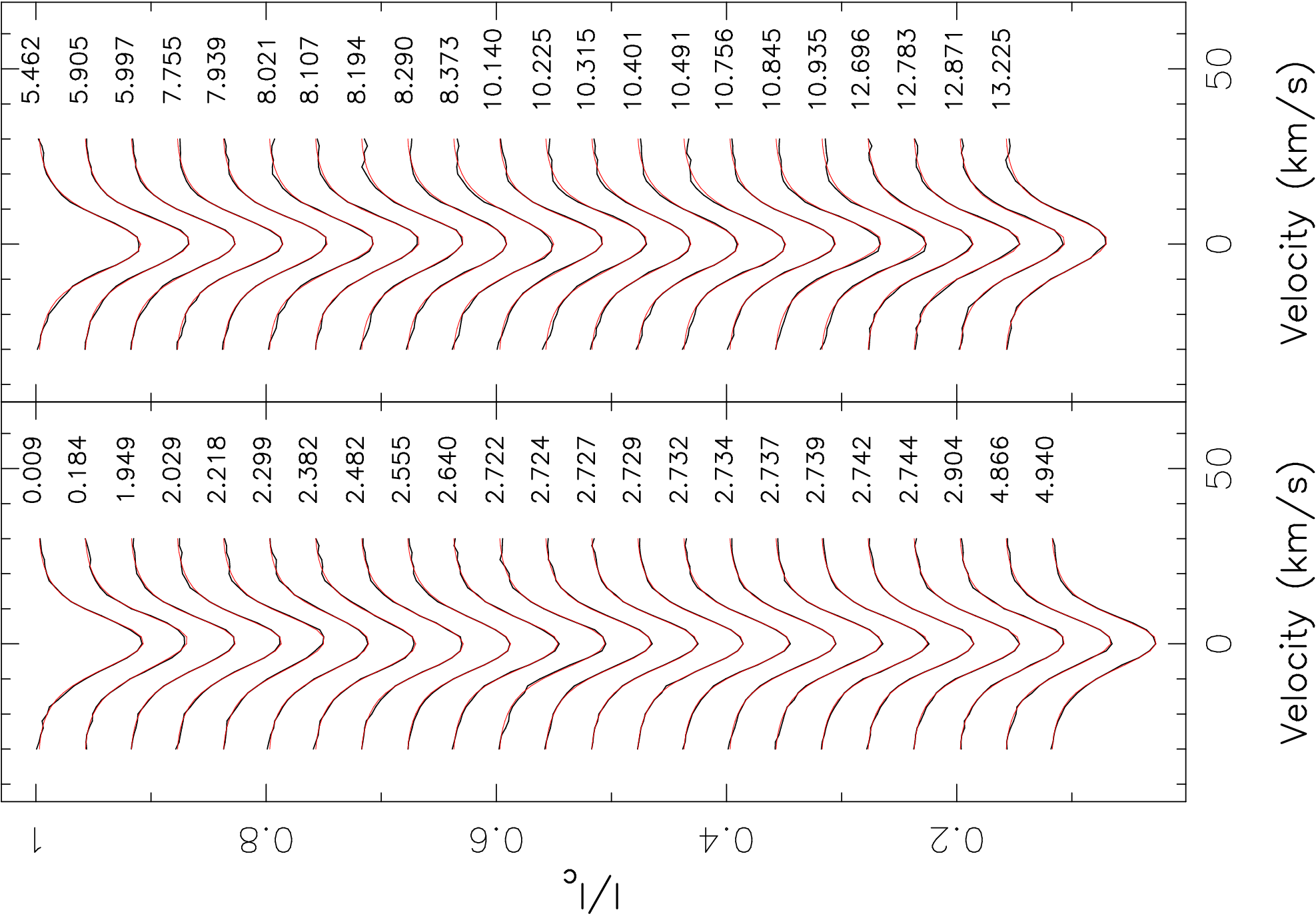}\vspace{0mm}}   
\center{\includegraphics[scale=0.28,angle=-90]{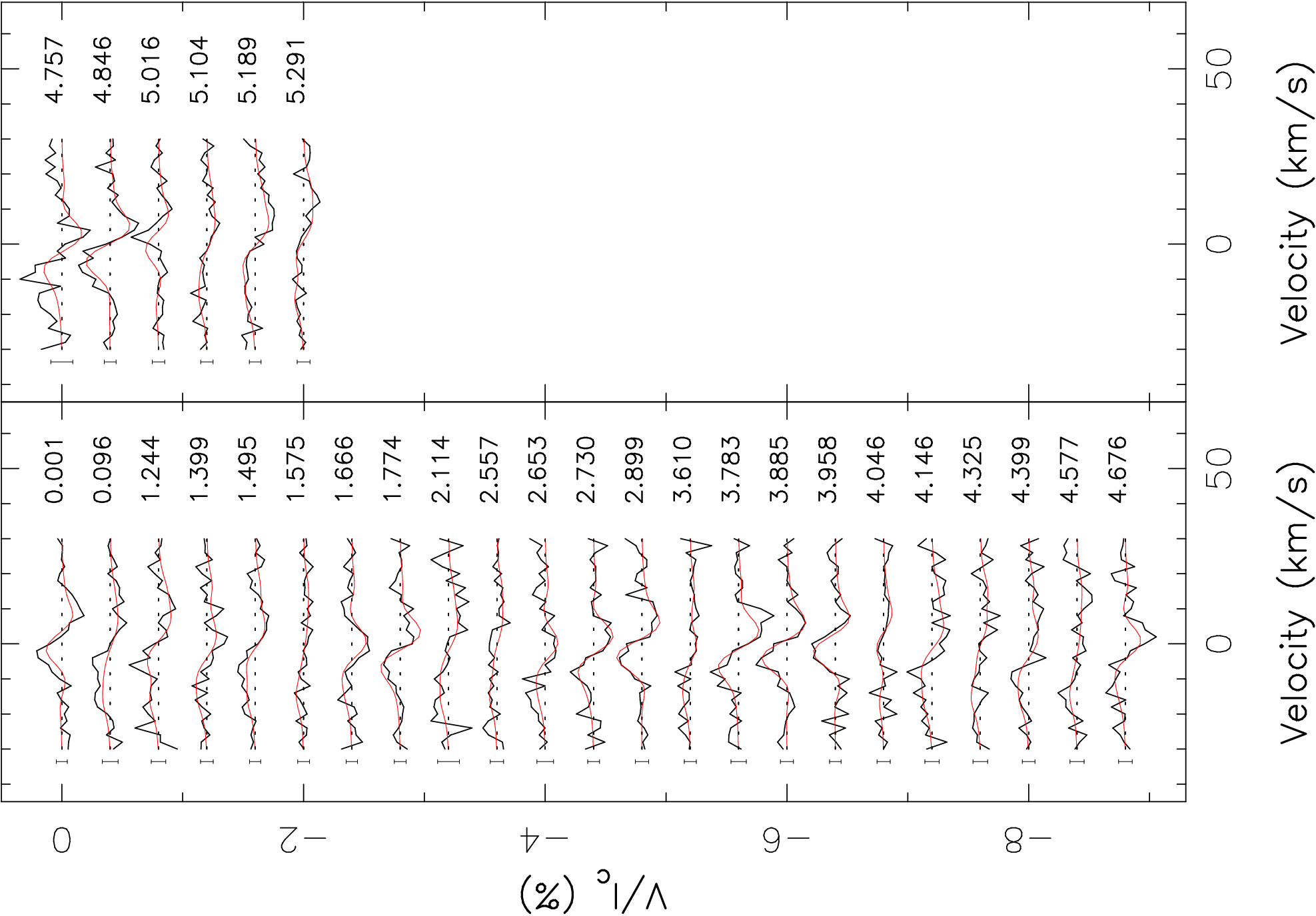}\hspace{2mm}\includegraphics[scale=0.28,angle=-90]{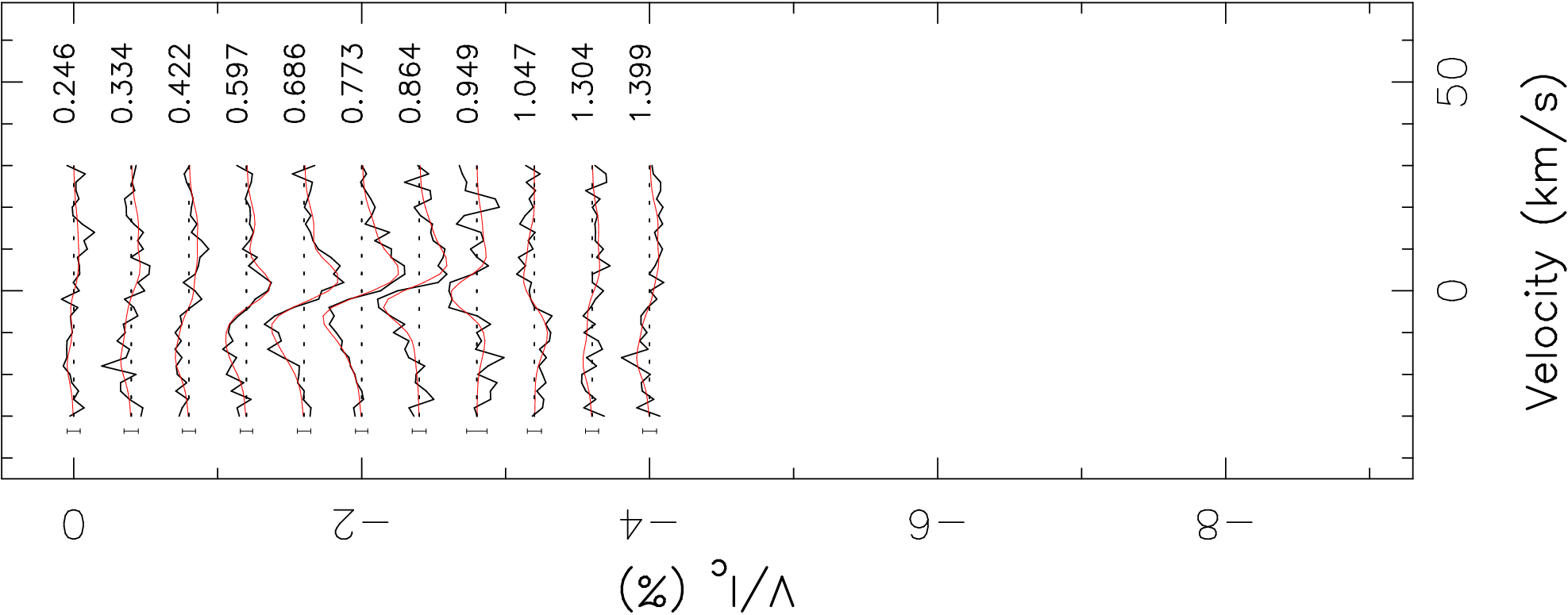}\hspace{2mm}\includegraphics[scale=0.28,angle=-90]{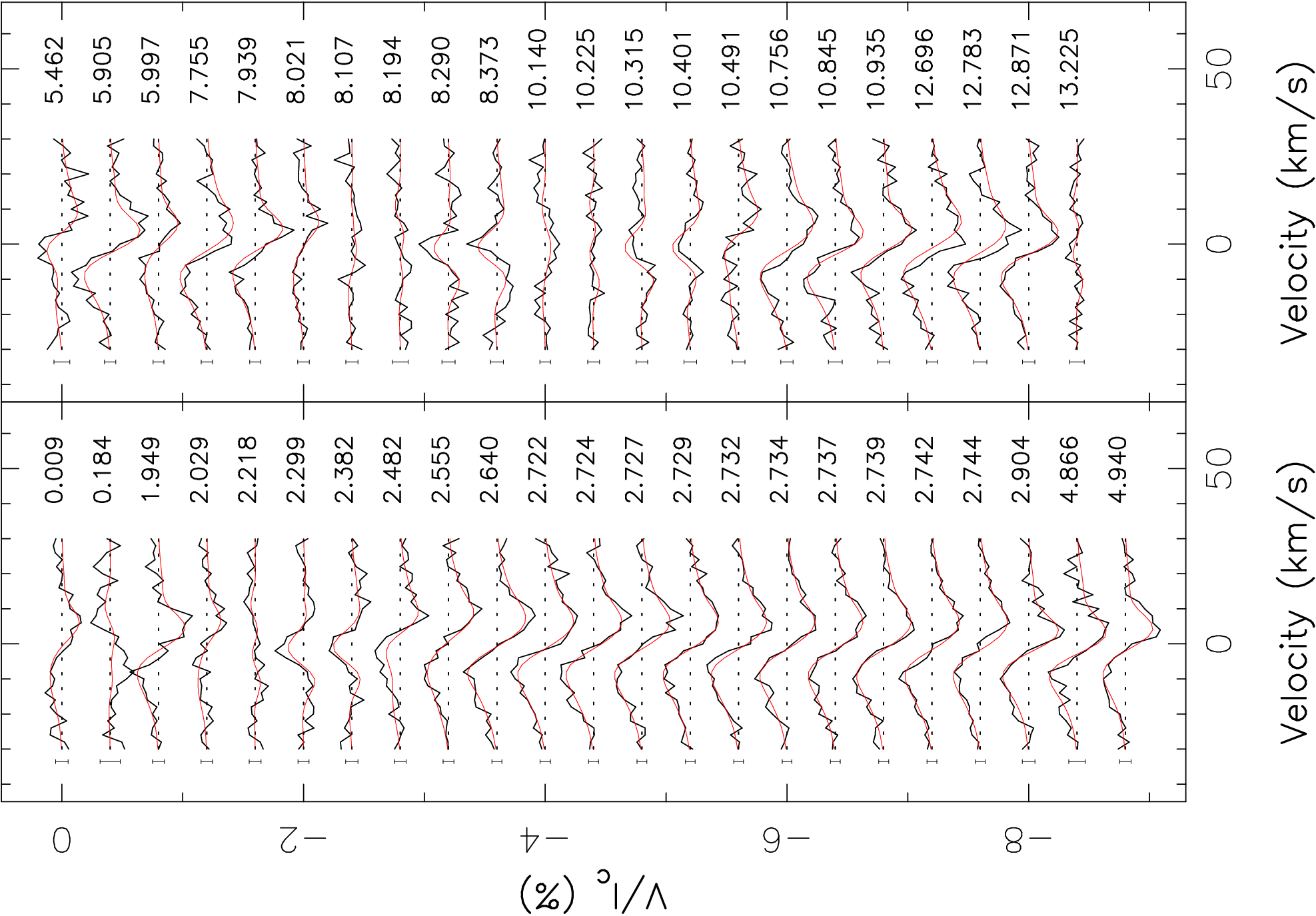}}
\caption[]{Observed (thick black line) and modeled (thin red line) LSD Stokes $I$ (top row) and $V$ (bottom row) profiles of \irstr\ in the stellar rest frame, for seasons 2024, 2025, and 2026 
(from left to right).  Rotation cycles (counting from 0, 9, and 33 for 2024, 2025, and 2026, respectively; Table~\ref{tab:log}) are indicated to the right of the LSD profiles, and $\pm$1$\sigma$ 
error bars are shown to the left of the Stokes $V$ profiles.} 
\label{fig:fit}
\end{figure*}

\begin{figure*}[ht!] 
\centerline{\large 2024\raisebox{0.30\totalheight}{\includegraphics[scale=0.38,angle=-90]{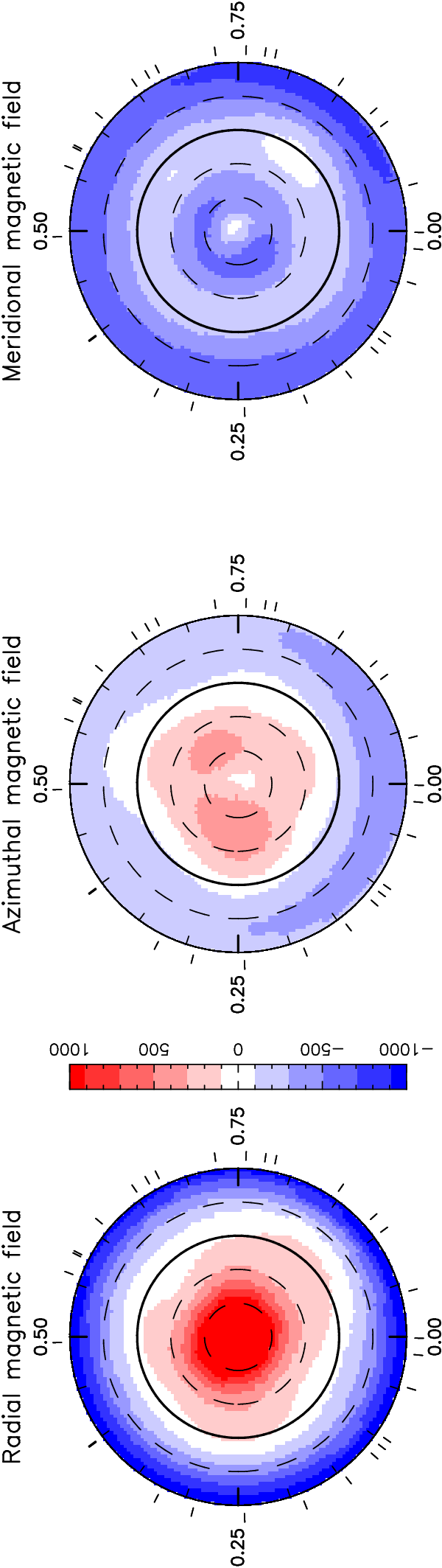}}\vspace{1mm}}
\centerline{\large 2025\raisebox{0.30\totalheight}{\includegraphics[scale=0.38,angle=-90]{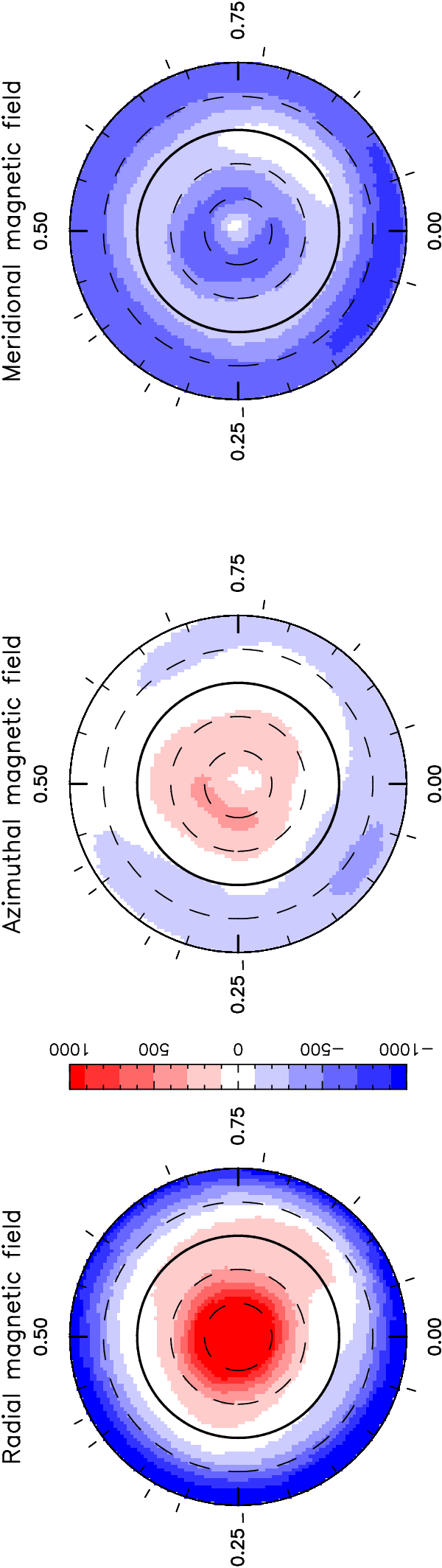}}\vspace{1mm}}
\centerline{\large 2026\raisebox{0.30\totalheight}{\includegraphics[scale=0.38,angle=-90]{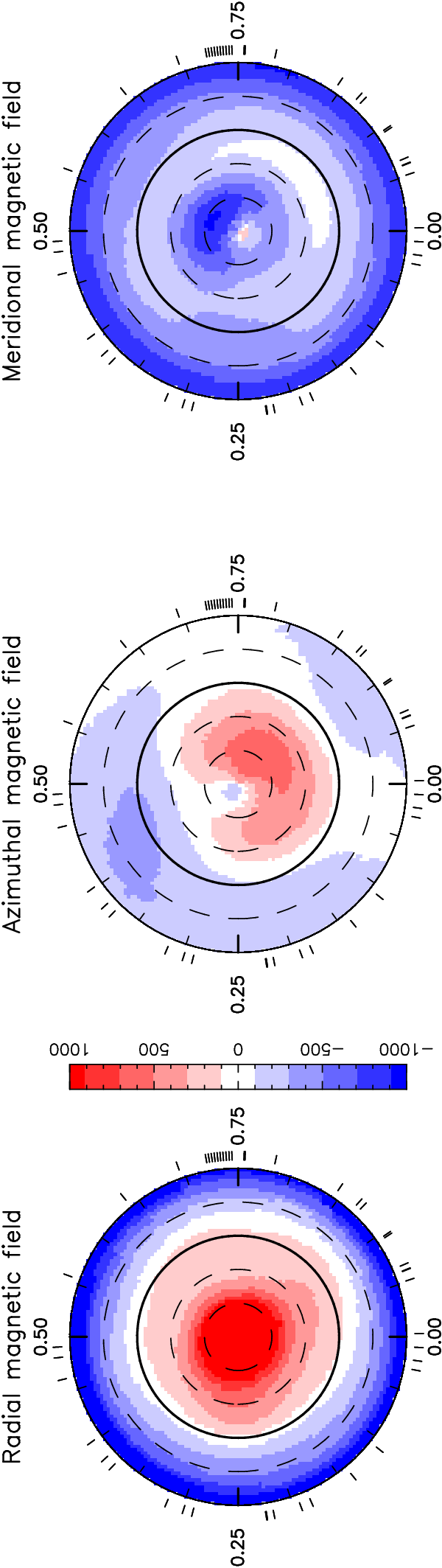}}} 
\caption[]{Maps of large-scale field at the surface of \irstr\ reconstructed with ZDI for epochs 2024, 2025, and 2026 (top to bottom rows) from the LSD Stokes $I$ and $V$ profiles of 
Fig.~\ref{fig:fit}, showing the radial, azimuthal, and meridional components in spherical coordinates (left, middle, and right columns; units in G).  Maps are displayed in a flattened 
polar projection, with the north pole at the center, the equator shown as a bold line, and outer ticks marking phases of observations.   Positive radial, azimuthal, and meridional fields 
point outward, counterclockwise, and poleward, respectively. }
\label{fig:map}
\end{figure*} 

Local synthetic Stokes $I$ and $V$ profiles are computed for each surface element using the Unno-Rachkovsky solution of the polarized radiative-transfer
equation for a plane-parallel Milne-Eddington atmosphere \citep{Landi04}, assuming a linear limb-darkening law with a coefficient of 0.35 \citep{Claret12}.  At
each observed rotational phase, the contributions from all visible surface elements are added to obtain the synthetic disk-integrated profiles.  Their mean
wavelength (1750~nm) and effective Land\'e factor (1.2) are chosen to match those of the observed LSD profiles.  We adopt a local Doppler width of
$\vD=2.5$~\kms, following \citet{Donati25b}.  We again introduce two filling factors, both assumed to be uniform over the stellar surface: $f_V$ describes the
large-scale magnetic field probed by the Stokes $V$ profiles, and $f_I$ the small-scale magnetic field responsible for Zeeman broadening in the Stokes $I$
profiles. Thus, a surface element reconstructed with a magnetic-field strength $B$ is assumed to contain a field of strength $B/f_V$ over a fraction $f_V$ of
its area when modeling the Stokes $V$ profiles, and analogously over a fraction $f_I$ when modeling Stokes $I$ profiles.  This prescription provides a
consistent treatment of Zeeman broadening in both Stokes $I$ and $V$ profiles, while maintaining a large-scale-to-small-scale magnetic-flux ratio, $f_V/f_I$,
compatible with values inferred for active, low-mass stars \citep[e.g.,][]{Morin10, Kochukhov21}. We adopted $f_I=0.75$, consistent with the {\tt ZeeTurbo}
analysis (Sect.~\ref{sec:str}), and $f_V=0.30$, as derived for similar young stars \citep[e.g.,][]{Donati25c}.  Synthetic light curves are computed in an
analogous manner by summing the contributions from all visible surface elements at each rotational phase, with the cell contributions depending on the local
brightness and limb angle.

\begin{table}[t!]
\caption{Large-scale and small-scale fields measured from the magnetic topologies derived with ZDI in all subsets.}
\centering
\resizebox{\linewidth}{!}{
\begin{tabular}{lccccccc}
\hline
\hline
         & \multicolumn{7}{c}{Stokes $I$ \& $V$ analysis ($f_I=0.75$, $f_V=0.30$, $\vD=2.5$~\kms)}    \\
\hline
Season   & <$B_V$> & <$B_I$> & <$B_s$> & \Bd  & tilt / phase & \Bo  & pol/axi   \\
         &  (kG)   & (kG)    & (kG)    & (kG) & (\degr / )   & (kG) & (\%)      \\
\hline
2024     & 0.82   & 2.0   & 1.4   & 1.08 &   7 / 0.69 & 0.50 & 93 / 98 \\
2025     & 0.83   & 2.1   & 1.4   & 1.13 &  13 / 0.69 & 0.56 & 97 / 97 \\
2026     & 0.95   & 2.4   & 1.5   & 1.26 &   9 / 0.90 & 0.67 & 95 / 96 \\
\hline
\end{tabular}}
\tablefoot{Columns 2 and 3 list the quadratically averaged large-scale field (<$B_V$>) and small-scale field (<$B_I$>) over the stellar surface.
Column~4 gives the time-averaged small-scale field integrated over the visible hemisphere <$B_s$> (to be compared with the average <$B$> measured with {\tt ZeeTurbo},
Sect.~\ref{sec:mag}).  Columns~5 to 8 list the polar strength of the dipole component \Bd, the tilt of the dipole component to the rotation axis, and the phase toward which it is tilted, 
the polar strength of the octupole component, and the amount of magnetic energy reconstructed in the poloidal component of the field and in the axisymmetric modes of this component.  
Typical error bars on field values, fractional amounts of magnetic energy, and dipole tilts are about 0.1~kG, 5\%, and 5\degr. }
\label{tab:mag}
\end{table}

Figure~\ref{fig:fit} presents the ZDI fits to the LSD Stokes $I$ and $V$ profiles for the three subsets, while Fig.~\ref{fig:map} shows the corresponding
reconstructed magnetic maps.  The main magnetic properties of all reconstructed maps are summarized in Table~\ref{tab:mag}.  The recovered magnetic topology is
predominantly poloidal and axisymmetric, and exhibits a clear positive radial field feature close to the pole at all times.  The inferred dipole component
ranges from 1.08 to 1.26~kG and accounts for about 80\% of the reconstructed poloidal magnetic energy.  The slight difference with our previous study reflects
the small change in the modeling parameters (in particular $f_V$).  The octopolar component is mostly axisymmetric and parallel to the dipole component, with an
average strength of about half that of the dipole.  We also note the clear presence of azimuthal field rings (one per hemisphere) encircling the star at
intermediate latitudes, which may reflect dynamo action operating throughout the whole convective zone and strong enough to regenerate toroidal field up to the
stellar surface.   Alternatively, it may be related to field lines connecting the star to the inner regions of the accretion disk rotating at a different rate
(Sect.~\ref{sec:act}),  inducing magnetic stresses onto the large-scale field that propagate to the stellar surface.  The mean small-scale magnetic field
reconstructed by ZDI, <$B_s$>, ranges from 1.4 to 1.5~kG (Table~\ref{tab:mag}), consistent with the average field strength inferred from {\tt ZeeTurbo}
(<$B$>$=1.65\pm0.10$~kG, Sect.~\ref{sec:str}).  

The brightness maps reconstructed simultaneously with the magnetic images contain low-contrast features generating the observed photometric modulation inferred
from $dT$ (Fig.~\ref{fig:pho}).  We stress that these maps reflect the minimum amount of brightness features needed for reproducing both Stokes profiles and
photometry, whereas \irstr\ may actually host more axisymmetric brightness regions on its surface, in particular close to the pole where the reconstructed
magnetic field is strongest.  We also note that the modulation of <$B_s$> derived from the reconstructed ZDI maps is strongly anti-correlated with the
photometric and $dT$ curves in all three seasons with an average correlation slope of $-$340~K\,kG$^{-1}$, as expected from magnetic regions being cooler than
non-magnetic ones.

\section{RV modeling}
\label{sec:rvs}

\begin{figure*}[ht!]
\centerline{\includegraphics[scale=0.7,angle=-90]{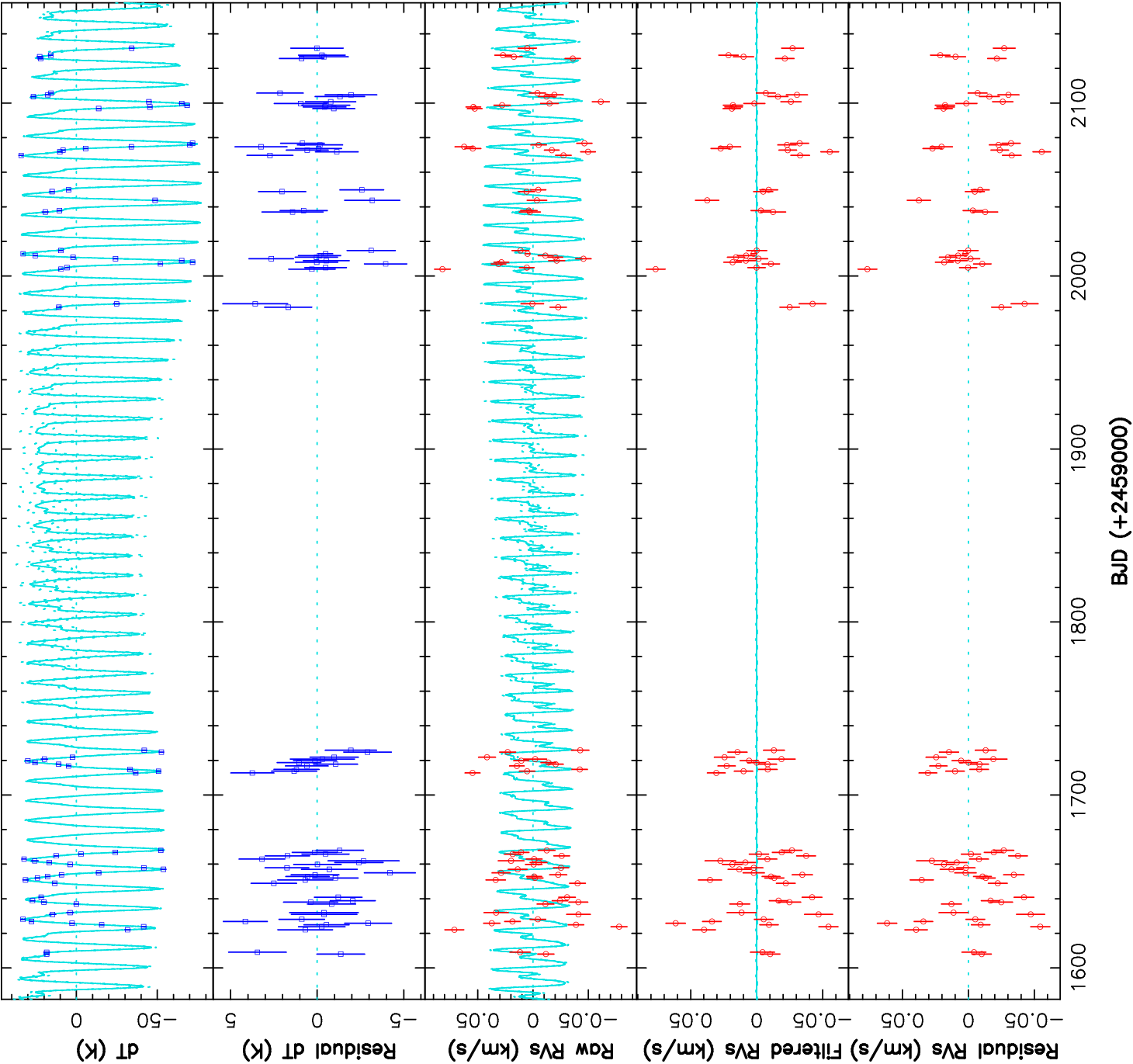}}
\caption[]{MCMC modeling of the LBL $dT$ (blue squares) and BERV-corrected RVs (red circles) of \irstr.  The cyan curves in the first and third panel show the model fit to $dT$ and RVs 
(full line: fit, dotted lines: 68\% confidence interval) including both the 2D GPR activity model (for $dT$ and RVs) and the planet signature (for RVs only).  The fourth panel shows the 
RVs filtered from the fitted activity signal, with the fitted planet signature depicted as a cyan line.  The residual $dT$ and RVs are displayed in the second and last panels, featuring 
rms levels of 1.66~K and 22.9~\ms, respectively. } 
\label{fig:gprv}
\end{figure*}

As in \citet{Donati25b}, we examined the nightly-averaged RVs derived by LBL, for which uncertainties based on photon noise ranged from 6.4 to 11.6~\ms\ (median
7.2~\ms).   On UT 2025 December 03, the planet transit was monitored with a total of 10 polarimetric sequences, yielding a photon noise error bar on the average
RV of 2.1~\ms.  We found that these RVs exhibited a clear trend with the barycentric Earth RV (BERV) correction as a result of spectral contamination by
residuals of OH emission sky lines, which we suppressed with a GPR fit to the RV versus BERV data using a purely exponential covariance function \citep[as
in][]{Donati26}.  The corrected LBL RVs are listed in Table~\ref{tab:log}.  We double checked with injection--recovery tests that the BERV correction of RVs did
not affect potential planetary RV signatures, especially at the orbital period of the known transiting planet.  In a second step, we simultaneously modeled both
$dT$ and the BERV-corrected RVs with 2D GPR \citep[following][]{Rajpaul15} where $dT$ is described by a GP and the RV activity signal by a linear combination of
the GP and of its time derivative.  We also included the RV signature from the transiting planet in the modeling, with a semi-amplitude $K_b$ that was free to
vary while the planet orbital period $P_b$ and its transit time $T_b$ were fixed to the most recent literature values \citep{Barber24,Barber25}.  The model thus
included nine free parameters (eight for the 2D GP and one for the planet), which were fitted with MCMC as described in Sect.~\ref{sec:mag}.  The fitted
parameters and error bars are listed in Table~\ref{tab:gprv} and the resulting fit is shown in Fig.~\ref{fig:gprv}.  

\begin{table}[t!]
\caption{2D GPR fit of the LBL $dT$ and BERV-corrected RVs.}
\centering
\resizebox{\linewidth}{!}{
\begin{tabular}{lccl}
\hline
\hline
Parameter   & Symbol & Value & Prior / Comment   \\
\hline
Rec.\ period (d)      & $\theta_2$  & $11.331\pm0.022$  & Gaussian (11.3, 0.5) \\
Evol.\ timescale (d)  & $\theta_3$  & $136\pm22$        & log Gaussian ($\log$ 130, $\log$ 2.0) \\
Smoothing             & $\theta_4$  & $0.58\pm0.09$     & Uniform  (0, 3)    \\
$dT$ &&& \\ 
GP amplitude (K)      & $\theta_1$  & $34.5^{+8.9}_{-7.1}$ & mod Jeffreys ($\sigma_{\rm dT}$) \\
White noise (K)       & $\theta_5$  & $1.9\pm0.4$       & mod Jeffreys ($\sigma_{\rm dT}$) \\
RVs &&& \\ 
GP amplitude 1 (\ms)  & $\theta_6$  & $2.8^{+2.5}_{-1.3}$ & mod Jeffreys ($\sigma_{\rm RV}$) \\
GP amplitude 2 (\ms)  & $\theta_7$  & $35.9^{+11.4}_{-8.7}$ & mod Jeffreys ($\sigma_{\rm RV}$) \\
White noise (\ms)     & $\theta_8$  & $24.7\pm2.1$      & mod Jeffreys ($\sigma_{\rm RV}$) \\
Planet &&& \\ 
Semi-amplitude (\ms)  & $K_b$       & $2.5^{+2.7}_{-1.3}$ & mod Jeffreys ($\sigma_{\rm RV}$) \\ 
Orbital period (d)    & $P_b$       & 8.834978          & fixed \citep{Barber24} \\ 
Transit JD (2459000+) & $T_b$       & 1641.8282         & fixed \citep{Barber25} \\ 
Orbital distance (au) & $a_b$       & 0.0792            & from $P_b$ and \mstar \\ 
Rms (K / \ms)         &             & 1.66 / 22.9       & for $dT$ / RVs \\
$\chisqr$             &             & 1.68 / 11.1       & for $dT$ / RVs \\
\hline
\end{tabular}}
\tablefoot{The parameters $\theta_6$ and $\theta_7$ describing the amplitude of the activity signature in the RV curve refer to the GP and its time derivative, respectively.  
The knees of the modified Jeffreys priors $\sigma_{\rm dT}$ and $\sigma_{\rm RV}$ are set to the median errors of $dT$ and RV (1.34~K and 7.2~\ms). }
\label{tab:gprv}
\end{table}

\begin{figure}[ht!]
\centerline{\includegraphics[scale=0.6,bb=-280 0 710 320]{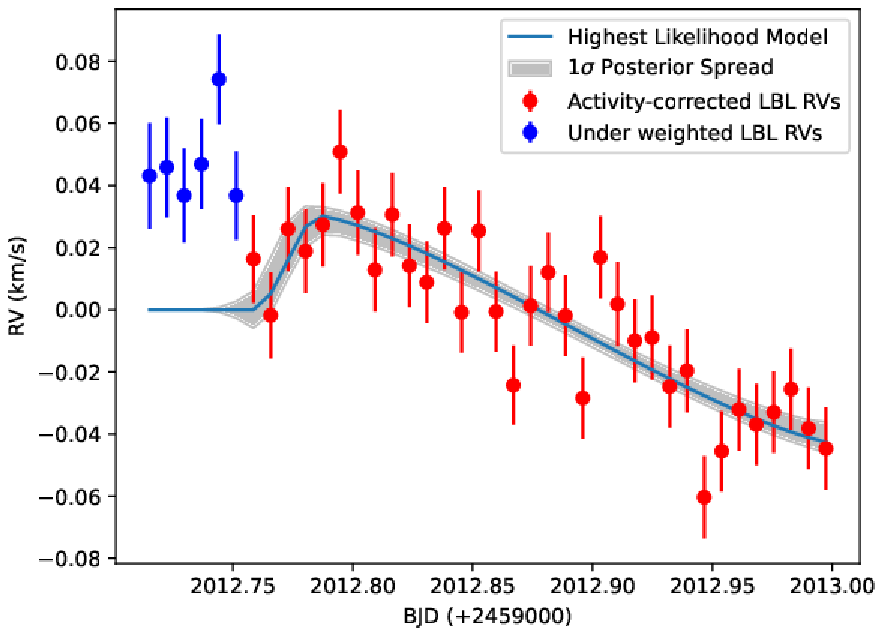}}
\caption[]{MCMC modeling of the RM effect of \irstr\ during the planet transit of 2025 December 03, once corrected from the activity signal depicted in Fig.~\ref{fig:gprv}.  The blue points, 
collected at air masses larger than 1.7, were down-weighted in the fit by magnifying their error bars by a factor of 3.  The \chisqr\ of the best fit is equal to 1.03. }  
\label{fig:rm}
\end{figure}

The RV activity signal is clearly detected and found to mostly depend on the time derivative of the GP describing $dT$, with a semi-amplitude of
$\theta_7=35.9^{+11.4}_{-8.7}$~\ms.  This is consistent with previous reports for similarly active young early-M stars \citep[e.g., AU~Mic;][]{Donati25}.  The
planet RV signature is not detected, despite an error bar on $K_b$ of $\sim$2~\ms\ and RV rms residuals of 22.9~\ms.  The periodogram of the activity-filtered
RVs (Fig.~\ref{fig:per}, middle panel), exhibits power at the orbital period of the transiting planet but with a phase that differs from the expected one
\citep{Barber25}.  We also note that there are additional peaks in the periodogram of the activity-filtered RVs, but all of them (including the strongest at a
period of 5.96~d) are well below the 0.1\% false alarm probability level usually required to claim a tentative detection.  

The 99.0\% and 99.9\% confidence upper limits on $K_b$ derived from the MCMC GPR modeling are equal to 8.7 and 11.4~\ms, corresponding to maximum planet masses
of 0.08 and 0.10~\mjup, respectively.  Injection--recovery tests yield consistent results, and show that $K_b=12.3$~\ms\ is required for the planet to be
detected with the usual logarithmic Bayes factor threshold of 5.   We conclude that the mass of the transiting planet is lower than 0.11~\mjup.  This constraint
is $\sim$3 times more stringent than that of our previous analysis \citep[at the same confidence level of 99.0{\%};][]{Donati25b}.  This improvement comes from
several factors, the twice larger number of RV points, the correction of RVs from the BERV trend, and finally the use of 2D GPR (applied to RV and $dT$
simultaneously) to model activity, reported to be more reliable than 1D GPR fits to RVs.  We also looked at the mass upper limits (using the same approach and
threshold) for companion planets with circular orbits and periods from 5 to 110~d (distances from 0.055 to 0.43~au) and found values ranging from 0.10 to
0.28~\mjup.  

We also used {\tt APERO} to extract the RVs from the 40 individual sub-exposures collected during the planet transit on UT 2025 December 03 (i.e., from BJD
2461012.72 to 2461013.00) to search for a model of the Rossiter-McLaughlin (RM) effect.  The transit egress and post-transit baseline were not obtained due to
premature termination of the observations.  Moreover, the first six points of the sequence, collected at air masses larger than 1.7 during the pre-transit
baseline, produced discrepant RVs, likely due to contaminating OH emission sky lines, and were down-weighted.  From all RVs we removed the GPR fit of the
activity signal derived from the modeling of the full data set (Fig.~\ref{fig:gprv}).  Over the 40 transit spectra, this RV activity signal amounts to an almost
linear trend ranging from $-$0.1 to 5.5~\ms\ (average slope of 20.1~\ms\ per day).  We then used the {\tt RmcL} python module of the {\tt PyAstronomy} package
\citep[implementing the analytical description of the RM effect of][]{Ohta05} to model the expected RV signature assuming a circular orbit, and coupled it with
the MCMC {\tt emcee} Python module \citep{ForemanMackey13} to infer the posterior distribution of the three main parameters, i.e., the time of mid transit
$T_0$, the planet to star radius ratio $\gamma$, and the sky-projected angle between the orbital and stellar rotation axes $\lambda$.  We further assumed an
orbital inclination of $i_b=88.3$\degr\ and a linear limb-darkening constant of $\epsilon=0.35$ \citep{Claret12}.  We found that
$T_0=2012.8962^{+0.0075}_{-0.0065}$ (+2459000), $\gamma=0.0862\pm0.0054$, and $\lambda=24.8^{+9.3}_{-8.4}$\degr, in agreement within error bars with the results
of \citet{Barber25} for all three parameters (Fig.~\ref{fig:rm}).  It implies in particular that the planet radius is $R_b=1.37\pm0.11$~\rjup\ and that the
upper limit on the planet bulk density is $0.043\pm0.010$~\gpcc, i.e., only about 3\% that of Jupiter and smaller than those of the four planets of the slightly
older system V1298~Tau \citep{Livingston26}.  In principle, the planet transit could also be studied with the Doppler shadow method \citep{Cameron10} applied to
the LSD profiles of the 40 Stokes $I$ transit spectra, or of the 10 corresponding Stokes $V$ spectra, but the S/N is too low for such an approach and no clear
transit signature was detectable in either dynamic spectra.

\section{Accretion, winds, and atmospheres}
\label{sec:act}

\subsection{Accretion rate and regime}

\begin{figure}[ht!]
\centerline{\includegraphics[scale=0.38,angle=-90]{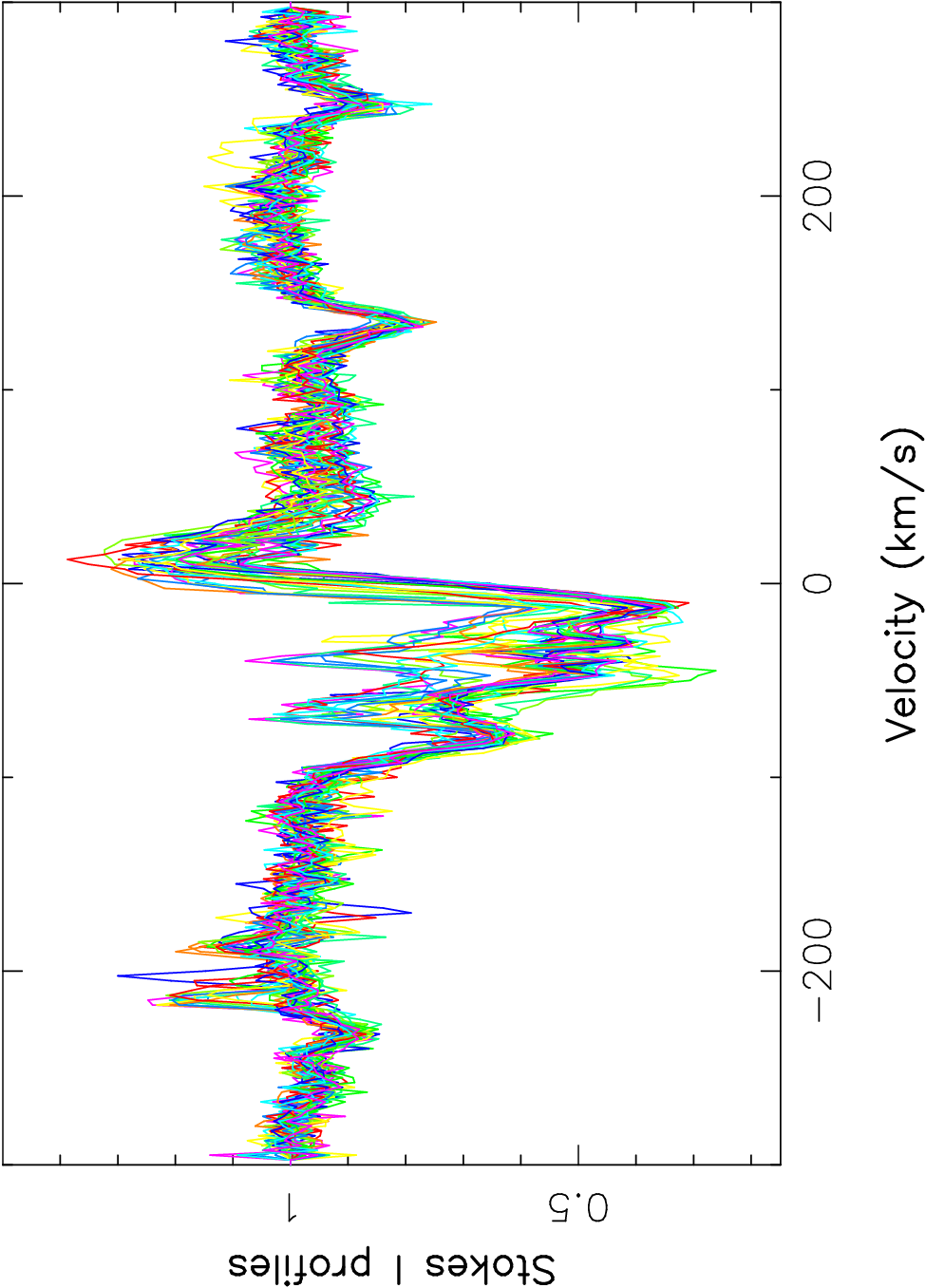}}
\caption[]{
Stacked Stokes $I$ profiles of the \mhei\ $\lambda$1083.3\,nm IRT in the stellar rest frame for season 2026.} 
\label{fig:hei}
\end{figure}

{\emr Extending the study of \citet{Donati25b}, we investigated variability in the \mhei\ $\lambda$1083.3\,nm triplet as a probe of accretion flows, and disk or stellar
winds.  The line profile during the 2026 season was narrower and less variable than in 2024 and 2025.  In particular, the blue wing extended no further than
$-$100~\kms\ whereas it reached down to $-$250~\kms\ in 2024 and 2025.  Moreover, most variability occurred in a velocity range of $-70$ to 0~\kms\ (Fig.~\ref{fig:hei}), 
with absorption getting weaker with time, especially in February and March 2026.  This suggests that the flow at the base of the disk wind, presumably traced by the 
low-velocity absorption \citep[as illustrated in Fig.~4 of][]{Donati25b}, continued to occult the star but got shallower with time, whereas the outer and faster disk 
wind flow, presumably probed by the high-velocity absorption, shifted out of our line of sight.  No periodicity nor modulation at \Prot\ was found in a running 
periodogram of the \mhei\ profile and only low level variability was observed in the red wing (between 50 and 100~\kms), with weak absorption occurring during the 
planet transit (as outlined below).  } 

We also examined the profile and variability of the \pab\ $\lambda$1282\,nm line as a possible indicator of accretion.  In \irstr, \pab\ is in absorption, with
a full width at half maximum 50\% larger than that of neighboring photospheric lines (25~\kms\ for \pab\ versus 16.0 and 16.5~\kms\ for the nearby \cai\ and
\tii\ lines).  This larger width reflects the lower molecular weight of H atoms as well as a contribution from a hot chromosphere partly filling the
photospheric absorption.  The running periodogram of the \pab\ line shows significant power in the line core at the rotation period in 2026
(Fig.~\ref{fig:pab}), presumably arising from rotationally modulated chromospheric emission.  No such modulation was found in 2024 and 2025.  A GPR fit to the
equivalent width (EW) of \pab\ (Table~\ref{tab:log}) with a QP kernel yielded a period of $11.335\pm0.032$~d, consistent with the \Prot\ measurements from \Bl,
$dT$, and RVs (Sects.~\ref{sec:mag} and \ref{sec:rvs}), and a modulation amplitude that increased from 0.6~\kms\  (2.6~picometer / pm) in 2024 up to 1.6~\kms\
(6~pm) in 2026, with an rms of 0.5~\kms\ (2.1~pm).   In 2026, maximum \pab\ core emission (i.e., minimum EW) occurred at rotation phase $0.35\pm0.05$, when the
closed loops of the large-scale field forming the magnetic equator were closest to the center of the stellar disk as seen from the Earth, and minimum emission
(maximum EW) occurred half a rotation cycle later when the open field lines near the pole (forming a stellar analog of a solar coronal hole) were oriented
toward the observer (Table~\ref{tab:mag}).  Maximum \pab\ core emission also coincided with the phase of the main reconstructed cool spot (Fig.~\ref{fig:pho}).   

The average \pab\ EW, equal to 6.2~\kms\ in the spectrum of \irstr, is within 0.5~\kms of that measured in the SPIRou spectra of non-accreting TTSs of similar
spectral type like TWA~9A \citep{Donati25}.  Moreover, we found no sign of transient redshifted absorption from occulting accretion funnels in our \pab\
profiles.  All this further confirms that the modulated \pab\ core emission we detected is of chromospheric origin, and that the contribution from accretion at
the surface of \irstr\ is at most equal to our detection threshold of $\sim$3~pm (0.7~\kms).  Using the stellar parameters of Table~\ref{tab:par} and the
scaling relations of \citet{Fiorellino25} between line EWs and accretion luminosities, our upper limit on the accretion-induced \pab\ EW of \irstr\ translates
into a maximum (upper limit) logarithmic accretion luminosity of $-4.2$ (in \lsun) and into a maximum logarithmic mass-accretion rate at the surface of the 
star of $\log \Mdot=-11.3$ (in \mspy).  

{\emr From this upper limit on the mass-accretion rate, the average intensity of the reconstructed large-scale dipole field ($1.2\pm0.11$~kG; Table~\ref{tab:mag}) and
the stellar parameters of Table~\ref{tab:par}, we found, following \citet{Bessolaz08}, that the magnetospheric truncation radius is located at >34~\rstar.  This
is well beyond the corotation radius, \rcor, located at 12.6~\rstar\ (0.093~au) so that $\rmag/\rcor>2.7$, which places \irstr\ in the propeller regime
\citep{Romanova04,Lii14,Romanova18}.  In such a regime however, most of the accreted disk material is expelled away through a wind anchored in the inner disk,
while accretion of the disk material toward the stellar surface only occurs sporadically.  This would imply that the mass accretion in the inner gas disk is 
potentially larger than the \Mdot\ upper limit derived from the \pab\ line, and thus that \rmag\ may be overestimated.  Besides, since the prescription of
\citet{Bessolaz08} was only tested against axisymmetric simulations featuring $\rmag\ll\rcor$, it is worth comparing it with estimates from other
studies, in particular those focused on magnetospheric accretion in the propeller regime \citep[e.g.,][]{Lii14} that may better match the case of \irstr.
Whereas \citet{Bessolaz08} based their prescription on the physical conditions required for the formation of steady magnetospheric funnel flows, alternate
approaches determined \rmag\ from the balance between magnetic and matter stresses \citep[e.g.,][]{Blinova16}, yielding smaller \rmag\ estimates.  In practice,
the \rmag\ prescriptions of \citet{Lii14} and \citet{Bessolaz08} both follow the standard formulation of \citet{Ghosh79}, but with a different scaling
coefficient \citep[as outlined in, e.g.,][]{Romanova25} which is about 25\% smaller in \citet{Lii14} and yields $\rmag>26$~\rstar\ (i.e., $\rmag/\rcor>2.1$).  

Empirical prescriptions derived from 3D modeling \citep{Kulkarni13,Blinova16,Pantolmos26} even yield substantially smaller \rmag\ estimates, of order
$\rmag/\rcor\approx1$, which primarily reflects a weaker dependence of \rmag\ on $\Bd^2/\Mdot$ presumably caused by a compression of the magnetosphere by the
accretion disk.  This would imply that \irstr\ is only marginally in propeller mode, especially if \Mdot\ measured from \pab\ is underestimated, and thus that accretion
should more or less proceed in a stable mode, with most of the disk material being accreted onto the star.  This is clearly not what we observed, suggesting
that these estimates of \rmag\ are too low in the case of \irstr.  Since these prescriptions were obtained with simulations of stable magnetospheric
accretion where $\rmag<\rcor$, it remains unclear whether the reported weak dependence of \rmag\ on $\Bd^2/\Mdot$ still holds in the propeller regime,
especially when extrapolated far beyond their original calibration ranges to the very high value of $\Bd^2/\Mdot$ characterizing \irstr\ and for which
the magnetosphere compression may not be as efficient.  For all these reasons, we think the more conventional \rmag\ estimates obtained above, both verifying 
$\rmag/\rcor>2.1$ and thus implying a fastness parameter $\omega_s=(\rmag/\rcor)^{3/2}>3.0$, are more likely to provide a realistic description 
of the magnetospheric environment of \irstr.  

The \mhei\ profile may serve as an independent diagnostic of the accretion regime.  Simulations of \citet{Romanova18} predict the conical wind to exhibit a
smaller opening angle (40-45\degr) and larger maximum velocities (well above the escape velocity \vesc, equal to 317~\kms\ for \irstr) in strong propellers than
in weaker ones, featuring a wind opening angle of $\sim$60\degr\ and a maximum velocity comparable to \vesc.  The varying \mhei\ profile of \irstr\ could
suggest the opening angle of the wind varied between seasons, and was smaller in 2026 (corresponding to a stronger propeller phase) when only the slow flow at
the base of the wind obscured the stellar disk while the fast flow further out in the wind did not (remaining undetected), then larger in 2024 and 2025 (weaker 
propeller phase) when both the slow and fast flows obscured the star and were detected.  
In this case however, \irstr\ should have triggered a collimated jet during strong propeller phases according to simulations \citep{Romanova18}, whereas no
spectral signature indicative of such a jet, for instance the \feiif\ J line at 1257.02~nm, was detected in our data.  An alternative option is that \irstr\
stayed in a similar moderate propeller regime over all seasons, and that the \mhei\ profile variability in the far blue wing rather reflected varying physical 
properties (density and optical depth, spatial location and extent) of the high-velocity wind component affecting its visibility for an Earth-based observer 
\citep[as in, e.g.,][]{Lii14}.  The reported weakening of the low-velocity blue-shifted \mhei\ absorption component in 2026 may come from similar variability 
affecting the flow at the base of the wind.  

Could the current magnetospheric accretion state be responsible for the anomalously slow rotation of \irstr?  For a star in the propeller regime, the star loses
AM through the field lines connecting to the disk and to the stellar corona, while the disk loses AM through both the field lines and the material expelled by
the conical wind.  Simulations of \citet{Romanova18} indicate that, in a medium-strength propeller case, AM loss from the star through the field lines $L_s$
dominates over the AM loss of the disk through the material expelled by the conical wind $L_m$ by a factor of $\sim$3 \citep[Fig.~12 of][]{Romanova18}.  If we
assume that the net AM loss scales as $L_m$ by $\Mdot \rmag^2 \Omega_s$ (where $\Omega_s$ is the stellar rotation rate) and use the conventional \rmag\ estimates
derived above, we infer a stellar spin-down time from the star-disk magnetic coupling $t_d \approx \mstar/\Mdot (k \rstar/\rmag)^2/3$ where $k$ is the stellar
gyration radius \citep[$\sim$0.45 for a star like \irstr;][]{Baraffe15}, yielding $t_d\approx16$~Myr.  This is longer than both the age of \irstr\ and the
spin up time resulting from stellar evolution (equal to $t_u=0.5 \rstar/\rdot\approx6$~Myr), suggesting that any consequential AM loss through a wind must 
have occurred at an earlier phase.  }

\subsection{Planetary atmosphere}

\begin{figure}
    \centering
    \includegraphics[width=0.95\columnwidth,bb=0 40 430 650]{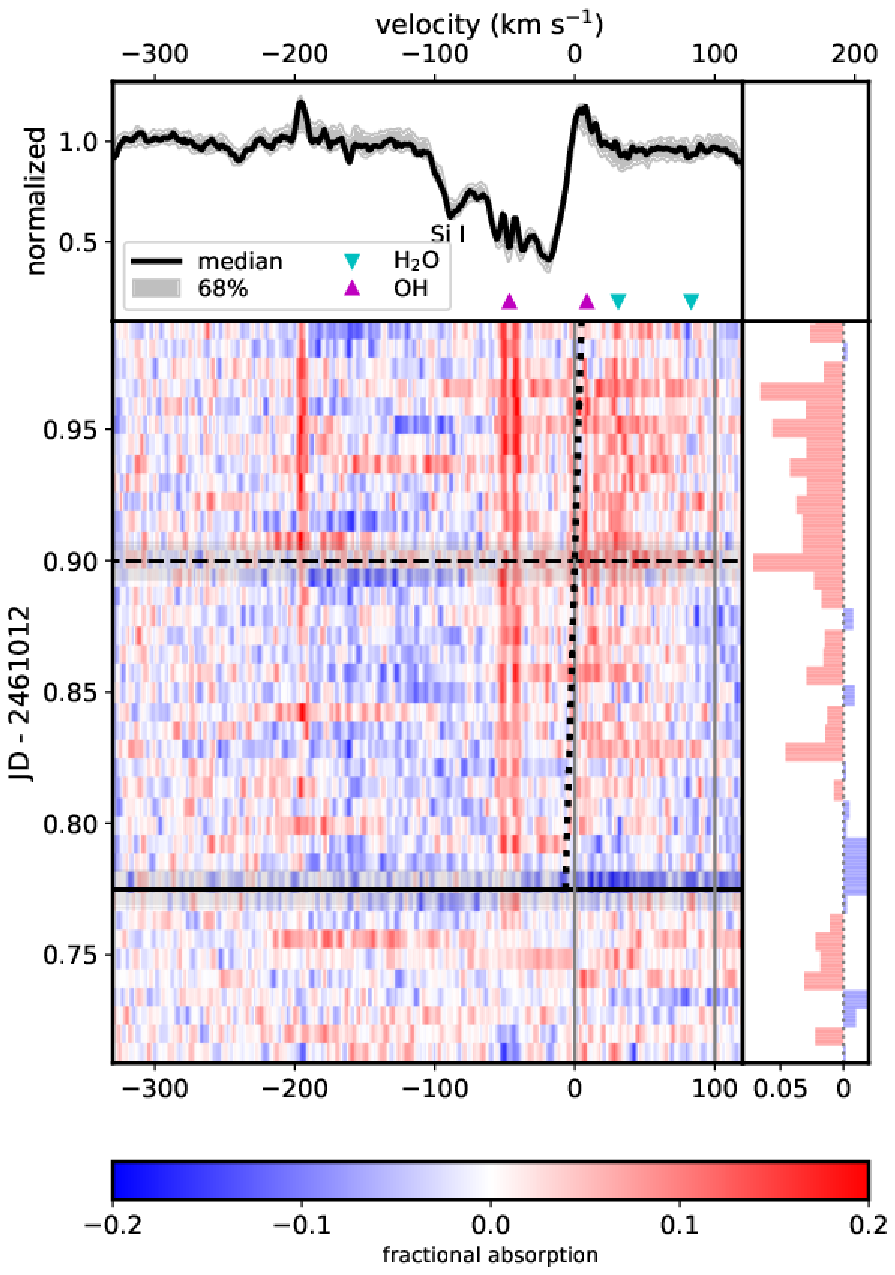}
    \caption{Top panel: Median and 68\% range of the SPIRou spectra of \irstr\ around the \mhei\ $\lambda$1083.3\,nm IRT in the stellar rest frame, showing 
emission from the star and blue-shifted absorption from circumstellar gas.  Main panel: Residuals (expressed as fractional absorption) after subtraction of 
the median of the pre-ingress baseline.  Transit ingress and center times are marked by solid and dashed lines, respectively.  The dotted line marks the planet 
rest-frame  during the transit.  Right panel:  Differential signal integrated over 0--100~\kms (marked by vertical gray lines in the main panel).}
    \label{fig:transit}
\end{figure}

We searched for excess \mhei\ absorption at or near the rest frame of the planet during a transit of the planet on UT 2025 December 03.  Ten spectra were
obtained over 1.5~hr of pre-transit baseline, 30 spectra during the transit, and none during the egress and post-transit baseline due to premature termination
of the observations.  Spectroscopic residuals in the neighborhood of the \mhei\ line, produced by subtraction of and normalization by the median of the
pre-ingress baseline, are shown in in Fig.~\ref{fig:transit}.  There appears to be anomalous red-shifted absorption (up to 5\% between 0 and +100~\kms)
following ingress, but the the limited time baseline of our observations does not permit us to conclude this is unambiguously  transit-related.  Moreover, this
could represent the underlying variability of accretion onto the star as was observed in \citet{Donati25b}.  Atmospheric escape manifesting as a planetary wind
is generally expected to produce blue-shifted absorption.  A planet with an atmosphere that fills its Roche lobe could feed a red-shifted accretion flow, but
would demand a (probably unrealistic) mass of <$0.5$~\me\ at this orbital period \citep{Rappaport13}.  Instead, the gas would have to escape in a
non-hydrostatic outflow (e.g., a magnetohydrodynamic wind driven by stellar high-energy irradiation) and accretion by the star could occur under certain
conditions of planet-star magnetic field geometry \citep{Colombo24}.    

\section{Summary and conclusions}
\label{sec:sum}

We monitored the transiting planet system \irstr, a member of the Taurus star-forming region, with CFHT/SPIRou from 2025 November to 2026 April, doubling the
total number of spectra relative to our previous investigation in 2024--2025 \citep{Donati25c} and increasing the observation baseline to 524~d.  These new
observations also included a transit of the Jovian-sized (but not Jovian-mass) planet on UT 2025 December 03.  Using this extended data set, we 
inferred new estimates of the stellar parameters, accounting for Zeeman broadening from small-scale magnetic fields.  We found: $\teff=3857\pm50$~K,
$\logg=3.96\pm0.10$~dex, $\vsini=7.2\pm0.5$~\kms, and <$B$>$=1.65\pm0.10$~kG.  \irstr\ is a $\mstar=0.85\pm0.12$~\msun\ star with $\rstar=1.60\pm0.08$~\rsun\ in
agreement with the PMS evolutionary tracks of \citet{Feiden16} that include magnetic fields.  

The two main magnetic activity proxies we studied, \Bl\ and $dT$, were detected at high significance and varied from $-69$ to 167~G, and from $-72$ to 34~K,
respectively confirming the presence of magnetic regions and temperature spots on the stellar surface.  Both \Bl\ and $dT$ were modulated by rotation with a
period $\Prot=11.33\pm0.02$~d.  Their modulation pattern evolved over a timescale of $\sim$130~d, with increasing amplitude over successive observation seasons.  

We used ZDI to reconstruct the magnetic topology and brightness maps at the stellar surface for three intervals; late 2024, early 2025, and late 2025 to early
2026.  The magnetic topology was mostly poloidal and dipolar, with a dipole component only slightly inclined by $\sim$10\degr\ to the rotation axis and a polar
strength increasing from 1.08 to 1.26~kG from 2024 to 2026.  A weak toroidal component was also detected as rings of azimuthal fields encircling the star at mid
latitudes (one ring per hemisphere).  These indicate either strong dynamo action generating toroidal fields up to the photosphere, or magnetic stresses
resulting from magnetic coupling of the star with its inner disk.  The small-scale field inferred from ZDI reaches 1.5~kG, consistent with that derived from
Zeeman line broadening in the median SPIRou spectrum of \irstr.  We also found that, as expected for magnetic features at the stellar surface, small-scale field
strength is anti-correlated with temperature (at an average rate of $-340$~K\,kG$^{-1}$).  

Using a simultaneous GP regression of both BERV-corrected RVs and $dT$, we found that RVs of \irstr\ mainly reflect stellar activity, with a semi-amplitude of
$\sim$36~\ms\ and a residual rms of 23~\ms.  The transiting planet is not detected, and we placed 99.0\% and 99.9\% confidence upper limits on $K_b$ of 8.7 and
11.4~\ms, yielding maximum planet masses of 0.08 and 0.10~\mjup, respectively.  Based on injection--recovery tests, we could limit the transiting planet mass to
$<$0.11~\mjup, and rule out additional planets on coplanar and circular 5--110-d  orbits (distances of 0.055--0.43~au) with masses exceeding 0.10 to 0.28~\mjup.  

RVs collected during the planet transit exhibited the RM effect with which we constrained the sky-projected angle between the orbital and stellar rotation axes
$\lambda$.   We found that $\lambda=25\pm9$\degr, i.e., slightly larger than zero, which may indicate that the transiting planet was also slightly affected by
whatever caused the system's unusual architecture and the misaligned outer disk.  {\emr Alternatively, this may reflect a past interaction of the planet with 
the inner disc tilted by an inclined stellar magnetosphere, when \Mdot\ was larger and \rmag\ was comparable to \rcor, that may have led to a gradual stochastic 
increase in the planet's orbital inclination \citep{Romanova26}. } 

We also found $R_b/\rstar=0.0862\pm0.0054$, meaning that $R_b=1.37\pm0.11$~\rjup.   It implies an upper limit on the planet bulk density of
$0.043\pm0.010$~\gpcc, only about 3\% that of Jupiter.  This is smaller than the densities of the four planets of the slightly older system V1298~Tau,
suggesting that \irstr~b is most likely a young inflated Neptune rather than a hot Saturn.  

We found rotational modulation in the core of \pab, likely attributable to chromospheric emission at the surface of \irstr, but no clear sign of accretion and
in particular no red-shifted absorption transients that usually probe accretion funnels crossing the stellar disk.  From \pab\ EWs, we could limit any accretion
onto the star to a rate of $\log\Mdot <-11.3$~dex, implying that \irstr\ is in propeller mode, {\emr most likely with $\rmag/\rcor>2.1$.  We also found that 
the blue wing of the \mhei\ triplet, tracing the conical wind from the inner accretion disk, was much less extended in 2026 than in 2024 and 2025.  This 
may reflect \irstr\ being in a propeller mode with a conical wind angle that varies in response to changes in \Mdot\ and/or \Bd, causing the observed variations 
in the blue wing of \mhei.  Alternatively, this \mhei\ variability may result from changes in the geometrical and/or physical conditions of the high-velocity 
wind component affecting its visibility for an Earth-based observer. From numerical simulations of accreting stars in propeller regime \citep{Romanova18}, we 
inferred a spin down timescale estimate of $\sim$16~Myr for \irstr, longer than both the age of \irstr\ and the spin up timescale from stellar evolution
($\sim$6~Myr). } 
It suggests that \irstr\ is already spinning up despite being in propeller mode, and that its unusually long \Prot\ most likely reflects a past phase of higher 
AM loss, possibly related to the presence of the close-in planet.  

We detected \mhei\ excess red-shifted absorption (up to 5\% within 0--100~\kms) during the transit, but the possibility of simultaneous accretion and the
limited baseline make it difficult to unambiguously attribute it to the planet's atmosphere.  

Our study further illustrated that \irstr\ is a prime target for documenting the magnetic interactions between young low-mass stars, the inner regions of their
planet forming transitional disks, and, possibly, their planets.  
Future observations should include simultaneous monitoring of \irstr\ at optical and nIR wavelengths, for instance with VISION / Wenaokeao at CFHT, to increase
sensitivity and provide simultaneous access to more spectral diagnostics, including the \hei\ $\lambda$588\,nm and the \caii\ IRT lines probing the footpoints
of accretion funnels as well as Balmer lines providing complementary accretion diagnostics in addition to the nIR ones discussed in the present paper.  Extended
spectropolarimetric and velocimetric monitoring in both domains may ultimately allow us to estimate the transiting planet mass, detect additional planets in the
system, and document the temporal evolution of the stellar magnetic field and of the conical wind from the inner disk.  Similarly, observations of additional
transits should reveal whether the red-shifted signal described here is indeed related to the planet.

\section*{Data availability}  The new SPIRou data used in this study will be publicly available at the Canadian Astronomy Data Center
(\url{https://www.cadc-ccda.hia-iha.nrc-cnrc.gc.ca}) in March 2027 (for the PI data) and 2028 (for the LP data).

\begin{acknowledgements}
This work benefited from the SIMBAD CDS database at URL {\tt http://simbad.u-strasbg.fr/simbad} and the ADS system at URL {\tt https://ui.adsabs.harvard.edu}.
We thank an anonymous referee for valuable comments on a previous version of the manuscript, which improved the discussion of the results.  AK was supported by
ADVANCED grant 149943, implemented by the Ministry of Culture and Innovation of Hungary from the National Research, Development and Innovation Fund, financed
under the NKKP ADVANCED funding scheme.  MA acknowledges support from Swiss NSF grant 2000-1-240076.  Our study is based on data obtained at the CFHT, operated
by the CNRC (Canada), INSU/CNRS (France) and the University of Hawaii.  The authors wish to recognize and acknowledge the very significant cultural role and
reverence that the summit of Maunakea has always had within the indigenous Hawaiian community.  
\end{acknowledgements}

\bibliographystyle{aa}
\bibliography{iras04new}
\clearpage

\begin{appendix}

\section{\irstr: Additional material}

\begin{figure*}[ht!]
\centerline{\includegraphics[scale=0.6,bb=20 40 900 610]{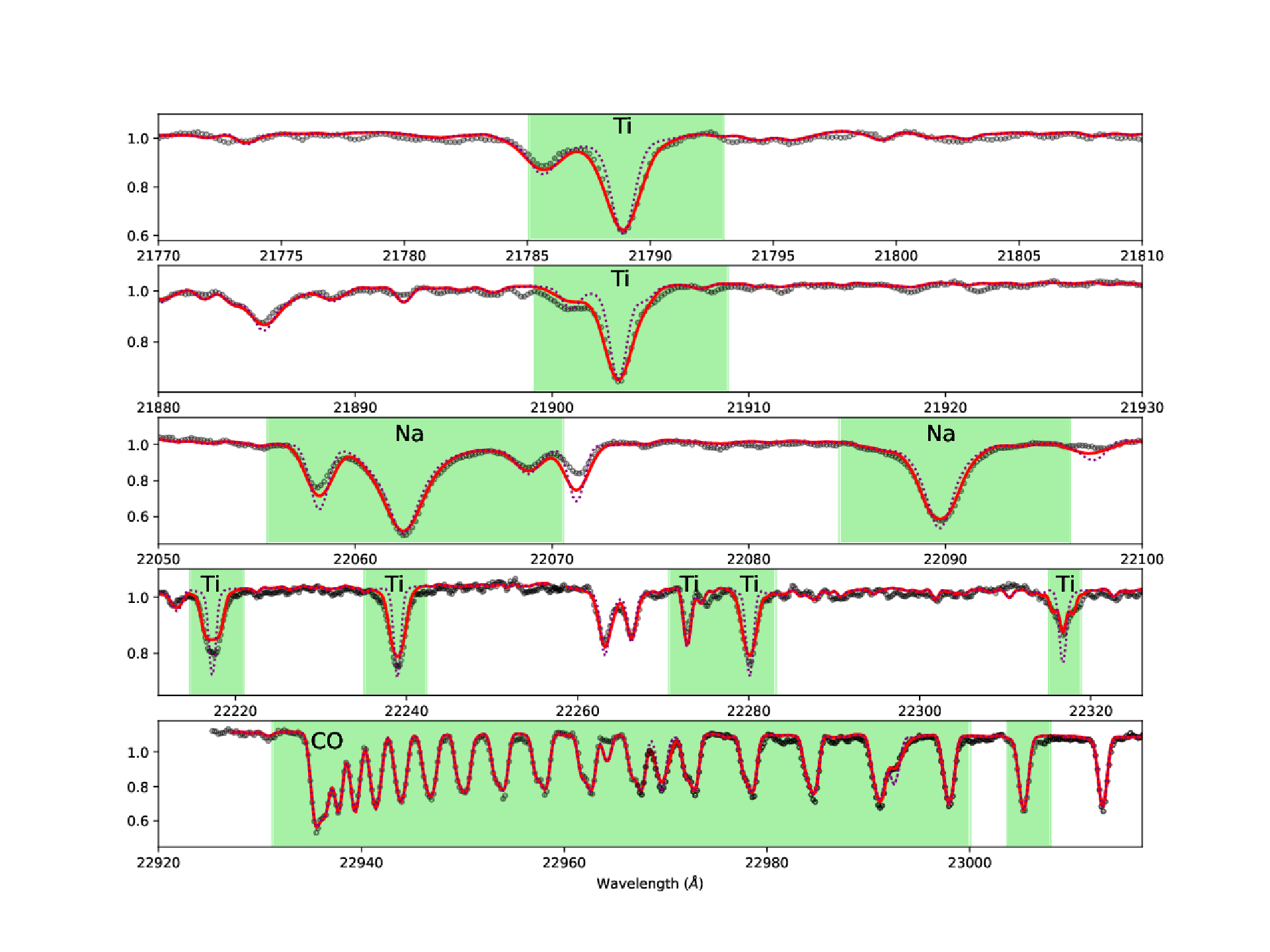}}
\caption[]{Small portion of our template SPIRou spectrum of \irstr\ in the $K$ band (black circles), along with the optimal fit achieved
with {\tt ZeeTurbo} (red line) using the modeling approach of \citet{Cristofari23}.  The green 
areas indicate spectral regions considered in the fit, and the purple dotted line shows the model with no magnetic field. }
\label{fig:spc}
\end{figure*}

Figure~\ref{fig:spc} shows the fit with {\tt ZeeTurbo} to the template SPIRou spectrum of \irstr\ in the $K$ band.  

\section{SPIRou observations: Additional material}
\label{sec:appA}

Table~\ref{tab:log} provides the observation log for the SPIRou spectra of \irstr

\begin{table*}[ht!]
\caption[]{Observing log of our SPIRou observations of \irstr.} 
\centering
\resizebox{0.73\linewidth}{!}{
\begin{tabular}{cccccccccccc}
\hline
\hline
BJD        & UT date & BERV   & $c$ / $\phi$ & $\phi_b$ & t$_{\rm exp}$ & S/N   & $\sigma_V$           & \Bl\  &   LBL RV  &  $dT$  & EW \pab\ \\
(2459000+) &         & (\kms) &            &          &   (s)         & ($H$) & ($10^{-4} I_c$)      &(G)    &   (\ms)   &  (K)   & (\kms)   \\
\hline
1608.0143940 & 24 Oct 2024 & 16.917 & 0 / 0.001 & 0.173 & 2128.5 & 147 & 4.32 & 24$\pm$11 & -11.6$\pm$7.3 & 18.4$\pm$1.4 & 4.2$\pm$0.4 \\
1609.0920572 & 25 Oct 2024 & 16.278 & 0 / 0.096 & 0.295 & 2407.1 & 119 & 6.10 & 64$\pm$16 & 11.7$\pm$9.1 & 18.4$\pm$1.7 & 5.6$\pm$0.4 \\
1622.0988784 & 07 Nov 2024 & 10.291 & 1 / 0.244 & 0.767 & 2407.1 & 124 & 5.32 & 65$\pm$15 & 71.1$\pm$8.5 & -31.6$\pm$1.6 & 5.6$\pm$0.4 \\
1623.8468610 & 09 Nov 2024 & 9.981 & 1 / 0.399 & 0.965 & 2351.4 & 144 & 4.47 & 10$\pm$13 & -77.8$\pm$7.2 & -41.6$\pm$1.3 & 6.6$\pm$0.4 \\
1624.9390119 & 10 Nov 2024 & 9.250 & 1 / 0.495 & 0.088 & 2039.3 & 147 & 4.26 & 48$\pm$12 & -38.8$\pm$7.0 & -15.6$\pm$1.3 & 6.0$\pm$0.4 \\
1625.8439799 & 11 Nov 2024 & 8.997 & 1 / 0.575 & 0.191 & 2044.9 & 147 & 4.19 & 20$\pm$12 & 37.3$\pm$7.3 & 2.7$\pm$1.4 & 6.8$\pm$0.4 \\
1626.8787366 & 12 Nov 2024 & 8.415 & 1 / 0.666 & 0.308 & 2078.3 & 146 & 4.16 & -10$\pm$12 & 18.6$\pm$7.0 & 27.8$\pm$1.3 & 6.9$\pm$0.4 \\
1628.1004148 & 13 Nov 2024 & 7.315 & 1 / 0.774 & 0.446 & 2395.9 & 145 & 4.55 & 13$\pm$12 & -4.4$\pm$7.1 & 33.0$\pm$1.3 & 5.6$\pm$0.4 \\
1631.9550217 & 17 Nov 2024 & 5.655 & 2 / 0.114 & 0.882 & 2407.1 & 92 & 7.93 & 44$\pm$23 & 33.3$\pm$10.9 & 3.9$\pm$2.0 & 6.7$\pm$0.4 \\
1636.9760053 & 22 Nov 2024 & 2.995 & 2 / 0.557 & 0.451 & 2407.1 & 132 & 5.09 & 38$\pm$14 & -11.2$\pm$7.5 & 0.1$\pm$1.4 & 6.7$\pm$0.4 \\
1638.0567321 & 23 Nov 2024 & 2.260 & 2 / 0.653 & 0.573 & 2407.1 & 121 & 6.28 & 23$\pm$17 & -41.0$\pm$8.5 & 20.1$\pm$1.6 & 6.3$\pm$0.4 \\
1638.9277689 & 24 Nov 2024 & 2.085 & 2 / 0.730 & 0.672 & 2301.2 & 144 & 4.54 & 27$\pm$12 & -24.4$\pm$7.0 & 27.1$\pm$1.3 & 6.2$\pm$0.4 \\
1640.8493921 & 26 Nov 2024 & 1.254 & 2 / 0.899 & 0.889 & 2368.1 & 139 & 4.96 & 25$\pm$14 & -30.8$\pm$7.5 & 21.8$\pm$1.4 & 6.4$\pm$0.4 \\
1648.9055747 & 04 Dec 2024 & -3.128 & 3 / 0.610 & 0.801 & 2100.6 & 137 & 4.62 & 45$\pm$12 & -40.2$\pm$7.1 & 13.4$\pm$1.3 & 6.2$\pm$0.4 \\
1650.8658794 & 06 Dec 2024 & -4.065 & 3 / 0.783 & 0.023 & 2407.1 & 116 & 5.81 & 56$\pm$16 & 33.7$\pm$8.7 & 31.5$\pm$1.6 & 6.2$\pm$0.4 \\
1652.0129438 & 07 Dec 2024 & -4.995 & 3 / 0.885 & 0.153 & 2407.1 & 135 & 4.81 & 23$\pm$13 & -1.8$\pm$7.2 & 24.1$\pm$1.3 & 6.8$\pm$0.4 \\
1652.8490028 & 08 Dec 2024 & -5.065 & 3 / 0.958 & 0.247 & 2234.3 & 146 & 4.35 & -4$\pm$12 & -1.0$\pm$6.7 & 17.9$\pm$1.2 & 5.5$\pm$0.4 \\
1653.8467623 & 09 Dec 2024 & -5.580 & 4 / 0.046 & 0.360 & 2245.5 & 130 & 4.94 & 9$\pm$14 & -22.7$\pm$7.7 & 9.2$\pm$1.4 & 6.1$\pm$0.4 \\
1654.9702164 & 10 Dec 2024 & -6.451 & 4 / 0.146 & 0.487 & 2407.1 & 124 & 5.43 & 77$\pm$15 & 28.9$\pm$8.1 & -13.7$\pm$1.5 & 5.8$\pm$0.4 \\
1656.9989921 & 12 Dec 2024 & -7.555 & 4 / 0.325 & 0.717 & 2407.1 & 125 & 5.25 & 37$\pm$15 & 13.9$\pm$8.5 & -53.8$\pm$1.6 & \\
1657.8461617 & 13 Dec 2024 & -7.648 & 4 / 0.399 & 0.813 & 2245.5 & 138 & 4.59 & 58$\pm$13 & -25.3$\pm$6.9 & -41.6$\pm$1.3 & 6.7$\pm$0.4 \\
1659.8565597 & 15 Dec 2024 & -8.700 & 4 / 0.577 & 0.041 & 2295.6 & 130 & 5.18 & 42$\pm$14 & -0.6$\pm$7.4 & 3.9$\pm$1.4 & 6.3$\pm$0.4 \\
1660.9820562 & 16 Dec 2024 & -9.552 & 4 / 0.676 & 0.168 & 2373.6 & 128 & 5.19 & 42$\pm$14 & -5.0$\pm$7.6 & 16.9$\pm$1.4 & 7.2$\pm$0.4 \\
1661.8967913 & 17 Dec 2024 & -9.828 & 4 / 0.757 & 0.271 & 2407.1 & 89 & 8.16 & 56$\pm$24 & 19.8$\pm$11.6 & 25.8$\pm$2.0 & 7.4$\pm$0.4 \\
1662.9070342 & 18 Dec 2024 & -10.359 & 4 / 0.846 & 0.386 & 2401.5 & 141 & 4.64 & 29$\pm$12 & -1.0$\pm$7.1 & 32.4$\pm$1.3 & 5.7$\pm$0.4 \\
1664.8320040 & 20 Dec 2024 & -11.137 & 5 / 0.016 & 0.604 & 2395.9 & 139 & 4.68 & -3$\pm$13 & -25.9$\pm$7.1 & 12.5$\pm$1.3 & 6.7$\pm$0.4 \\
1665.8295021 & 21 Dec 2024 & -11.622 & 5 / 0.104 & 0.717 & 1978.0 & 134 & 4.66 & 32$\pm$13 & 18.5$\pm$7.2 & -2.8$\pm$1.4 & 6.7$\pm$0.4 \\
1666.7968469 & 22 Dec 2024 & -12.020 & 5 / 0.189 & 0.826 & 2111.8 & 141 & 4.43 & 67$\pm$12 & 10.8$\pm$7.1 & -24.0$\pm$1.3 & 6.2$\pm$0.4 \\
1667.9460719 & 23 Dec 2024 & -12.919 & 5 / 0.291 & 0.956 & 2384.8 & 138 & 4.61 & 43$\pm$13 & -12.3$\pm$7.5 & -52.1$\pm$1.4 & 6.2$\pm$0.4 \\
\hline
1712.7557814 & 06 Feb 2025 & -28.166 & 9 / 0.246 & 0.028 & 2407.1 & 144 & 4.40 & 36$\pm$12 & 54.7$\pm$6.7 & -36.6$\pm$1.2 & 5.9$\pm$0.4 \\
1713.7517826 & 07 Feb 2025 & -28.333 & 9 / 0.334 & 0.141 & 2407.1 & 140 & 4.53 & 42$\pm$13 & 5.3$\pm$7.0 & -50.7$\pm$1.3 & 5.6$\pm$0.4 \\
1714.7552796 & 08 Feb 2025 & -28.509 & 9 / 0.422 & 0.254 & 2407.1 & 147 & 4.32 & 58$\pm$12 & -42.2$\pm$7.0 & -33.0$\pm$1.3 & 5.5$\pm$0.4 \\
1716.7313956 & 10 Feb 2025 & -28.758 & 9 / 0.597 & 0.478 & 2407.1 & 150 & 4.19 & 67$\pm$11 & 14.6$\pm$6.5 & 4.9$\pm$1.2 & 6.3$\pm$0.4 \\
1717.7468824 & 11 Feb 2025 & -28.938 & 9 / 0.686 & 0.593 & 2407.1 & 143 & 4.40 & 92$\pm$13 & -20.5$\pm$6.8 & 11.0$\pm$1.3 & 7.2$\pm$0.4 \\
1718.7253109 & 12 Feb 2025 & -29.015 & 9 / 0.773 & 0.704 & 2407.1 & 147 & 4.23 & 111$\pm$11 & -13.9$\pm$6.7 & 25.6$\pm$1.3 & 7.1$\pm$0.4 \\
1719.7597841 & 13 Feb 2025 & -29.224 & 9 / 0.864 & 0.821 & 2407.1 & 140 & 4.46 & 74$\pm$13 & 10.6$\pm$6.8 & 30.1$\pm$1.2 & 6.3$\pm$0.4 \\
1720.7188669 & 14 Feb 2025 & -29.237 & 9 / 0.949 & 0.929 & 2407.1 & 99 & 6.51 & -35$\pm$20 & -1.9$\pm$10.3 & 19.8$\pm$1.9 & 5.7$\pm$0.4 \\
1721.8351858 & 15 Feb 2025 & -29.598 & 10 / 0.047 & 0.056 & 2407.1 & 128 & 5.00 & -58$\pm$13 & 41.6$\pm$7.6 & 2.4$\pm$1.4 & 5.9$\pm$0.4 \\
1724.7468078 & 18 Feb 2025 & -29.672 & 10 / 0.304 & 0.385 & 2407.1 & 145 & 4.25 & 25$\pm$12 & 22.9$\pm$7.2 & -52.5$\pm$1.4 & 5.6$\pm$0.4 \\
1725.8192773 & 19 Feb 2025 & -29.888 & 10 / 0.399 & 0.507 & 2407.1 & 135 & 4.71 & 75$\pm$13 & -42.7$\pm$7.9 & -41.9$\pm$1.5 & 5.8$\pm$0.4 \\
\hline
1981.9967058 & 02 Nov 2025 & 13.062 & 33 / 0.009 & 0.502 & 2384.8 & 138 & 4.88 & 49$\pm$13 & -22.8$\pm$7.4 & 10.9$\pm$1.4 & 7.0$\pm$0.4 \\
1983.9707131 & 04 Nov 2025 & 12.195 & 33 / 0.184 & 0.726 & 2384.8 & 110 & 7.36 & -69$\pm$21 & 0.6$\pm$10.2 & -24.8$\pm$1.9 & 6.4$\pm$0.4 \\
2003.9723124 & 24 Nov 2025 & 2.083 & 34 / 0.949 & 0.990 & 2384.8 & 143 & 4.53 & 48$\pm$12 & 81.9$\pm$7.1 & 9.6$\pm$1.3 & 5.9$\pm$0.4 \\
2004.8851629 & 25 Nov 2025 & 1.809 & 35 / 0.030 & 0.093 & 2384.8 & 150 & 4.30 & 21$\pm$12 & 5.6$\pm$6.5 & 5.9$\pm$1.2 & 6.8$\pm$0.4 \\
2007.0239318 & 27 Nov 2025 & 0.364 & 35 / 0.218 & 0.335 & 2384.8 & 149 & 4.34 & -27$\pm$12 & 31.2$\pm$6.6 & -51.9$\pm$1.2 & 5.8$\pm$0.4 \\
2007.9366051 & 28 Nov 2025 & 0.078 & 35 / 0.299 & 0.439 & 2384.8 & 153 & 4.16 & -12$\pm$11 & 28.6$\pm$6.6 & -71.8$\pm$1.2 & 5.5$\pm$0.4 \\
2008.8795500 & 29 Nov 2025 & -0.285 & 35 / 0.382 & 0.545 & 2384.8 & 142 & 4.54 & 42$\pm$13 & -21.3$\pm$7.2 & -65.0$\pm$1.3 & 5.1$\pm$0.4 \\
2010.0082552 & 30 Nov 2025 & -1.177 & 35 / 0.482 & 0.673 & 2384.8 & 142 & 4.47 & 72$\pm$12 & -45.5$\pm$6.9 & -24.1$\pm$1.3 & 5.1$\pm$0.4 \\
2010.8386267 & 01 Dec 2025 & -1.228 & 35 / 0.555 & 0.767 & 2384.8 & 153 & 4.08 & 107$\pm$11 & -20.3$\pm$6.5 & 2.1$\pm$1.2 & 6.5$\pm$0.4 \\
2011.8075796 & 02 Dec 2025 & -1.676 & 35 / 0.641 & 0.877 & 2407.1 & 162 & 3.84 & 138$\pm$10 & -11.1$\pm$6.5 & 25.4$\pm$1.2 & 7.1$\pm$0.4 \\
2012.7262866 & 03 Dec 2025 & -2.040 & 35 / 0.722 & 0.981 & 2407.1 & 164 & 3.66 & 167$\pm$11 & & & \\
2012.7548862 & 03 Dec 2025 & -2.088 & 35 / 0.724 & 0.984 & 2407.1 & 169 & 3.73 & 145$\pm$11 & & & \\
2012.7837899 & 03 Dec 2025 & -2.147 & 35 / 0.727 & 0.987 & 2407.1 & 166 & 3.73 & 124$\pm$10 & & & \\
2012.8129725 & 03 Dec 2025 & -2.216 & 35 / 0.729 & 0.990 & 2407.1 & 164 & 3.77 & 131$\pm$10 & & & \\
2012.8417786 & 03 Dec 2025 & -2.291 & 35 / 0.732 & 0.994 & 2407.1 & 163 & 3.80 & 126$\pm$10 & & & \\
2012.8705299 & 03 Dec 2025 & -2.371 & 35 / 0.734 & 0.997 & 2407.1 & 167 & 3.73 & 125$\pm$10 & 5.0$\pm$2.1 & 33.0$\pm$0.4 & 6.7$\pm$0.4 \\
2012.8991356 & 03 Dec 2025 & -2.455 & 35 / 0.737 & 0.000 & 2407.1 & 163 & 3.85 & 124$\pm$10 & & & \\
2012.9285853 & 03 Dec 2025 & -2.540 & 35 / 0.740 & 0.004 & 2407.1 & 158 & 3.93 & 119$\pm$11 & & & \\
2012.9574108 & 03 Dec 2025 & -2.623 & 35 / 0.742 & 0.007 & 2407.1 & 161 & 3.89 & 125$\pm$10 & & & \\
2012.9863362 & 03 Dec 2025 & -2.703 & 35 / 0.745 & 0.010 & 2407.1 & 160 & 3.86 & 124$\pm$10 & & & \\
2014.7895381 & 05 Dec 2025 & -3.211 & 35 / 0.904 & 0.214 & 2407.1 & 143 & 4.49 & 96$\pm$13 & 11.3$\pm$7.5 & 9.7$\pm$1.4 & 7.0$\pm$0.4 \\
2037.0274261 & 27 Dec 2025 & -14.857 & 37 / 0.866 & 0.731 & 2384.8 & 124 & 6.12 & 78$\pm$18 & 2.9$\pm$9.5 & 19.2$\pm$1.8 & \\
2037.8589760 & 28 Dec 2025 & -14.931 & 37 / 0.940 & 0.825 & 2384.8 & 145 & 4.37 & 96$\pm$12 & 3.8$\pm$7.4 & 10.5$\pm$1.4 & 5.8$\pm$0.4 \\
2043.7761292 & 03 Jan 2026 & -17.387 & 38 / 0.462 & 0.495 & 2384.8 & 117 & 5.60 & 65$\pm$17 & -3.5$\pm$8.8 & -48.6$\pm$1.6 & 6.5$\pm$0.4 \\
2048.7992143 & 08 Jan 2026 & -19.545 & 38 / 0.905 & 0.064 & 2384.8 & 146 & 4.42 & 127$\pm$12 & 5.9$\pm$7.2 & 15.1$\pm$1.4 & 5.8$\pm$0.4 \\
2049.8383842 & 09 Jan 2026 & -20.055 & 38 / 0.997 & 0.181 & 2384.8 & 154 & 4.16 & 53$\pm$11 & -4.7$\pm$6.8 & 4.8$\pm$1.3 & 6.4$\pm$0.4 \\
2069.7576107 & 29 Jan 2026 & -26.388 & 40 / 0.755 & 0.436 & 2384.8 & 149 & 4.32 & 98$\pm$12 & -27.4$\pm$7.0 & 34.2$\pm$1.3 & 7.4$\pm$0.4 \\
2071.8439440 & 31 Jan 2026 & -27.086 & 40 / 0.939 & 0.672 & 2407.1 & 149 & 4.31 & 70$\pm$12 & -49.7$\pm$6.6 & 10.2$\pm$1.2 & 6.3$\pm$0.4 \\
2072.7700951 & 01 Feb 2026 & -27.137 & 41 / 0.021 & 0.777 & 2407.1 & 146 & 4.26 & 25$\pm$12 & -16.9$\pm$6.6 & 8.3$\pm$1.2 & 5.7$\pm$0.4 \\
2073.7445118 & 02 Feb 2026 & -27.292 & 41 / 0.107 & 0.887 & 2407.1 & 144 & 4.45 & -7$\pm$13 & 54.4$\pm$7.2 & -5.7$\pm$1.3 & 6.1$\pm$0.4 \\
2074.7244925 & 03 Feb 2026 & -27.453 & 41 / 0.194 & 0.998 & 2407.1 & 123 & 5.47 & -40$\pm$16 & 62.3$\pm$8.2 & -34.0$\pm$1.5 & \\
2075.8206591 & 04 Feb 2026 & -27.898 & 41 / 0.290 & 0.122 & 2407.1 & 140 & 4.76 & -19$\pm$13 & -5.0$\pm$6.9 & -70.1$\pm$1.3 & 5.3$\pm$0.4 \\
2076.7522042 & 05 Feb 2026 & -27.926 & 41 / 0.373 & 0.228 & 2407.1 & 143 & 4.55 & -22$\pm$13 & -46.4$\pm$6.8 & -71.8$\pm$1.3 & 4.4$\pm$0.4 \\
2096.7802778 & 25 Feb 2026 & -30.024 & 43 / 0.140 & 0.494 & 2407.1 & 154 & 3.99 & -16$\pm$11 & 52.7$\pm$6.6 & -13.7$\pm$1.2 & 6.0$\pm$0.4 \\
2097.7434401 & 26 Feb 2026 & -29.955 & 43 / 0.225 & 0.603 & 2407.1 & 147 & 4.25 & 9$\pm$12 & 54.0$\pm$6.6 & -45.4$\pm$1.2 & 6.6$\pm$0.4 \\
2098.7572455 & 27 Feb 2026 & -29.982 & 43 / 0.315 & 0.718 & 2407.1 & 148 & 4.18 & -37$\pm$12 & 28.0$\pm$7.3 & -68.4$\pm$1.4 & 5.1$\pm$0.4 \\
2099.7346417 & 28 Feb 2026 & -29.923 & 43 / 0.401 & 0.829 & 2407.1 & 138 & 4.47 & 19$\pm$13 & -14.8$\pm$8.0 & -65.1$\pm$1.5 & 5.2$\pm$0.4 \\
2100.7539344 & 01 Mar 2026 & -29.942 & 43 / 0.491 & 0.944 & 2407.1 & 140 & 4.45 & 80$\pm$13 & -61.2$\pm$7.7 & -44.8$\pm$1.4 & 5.6$\pm$0.4 \\
2103.7570087 & 04 Mar 2026 & -29.830 & 43 / 0.756 & 0.284 & 2407.1 & 140 & 4.59 & 95$\pm$13 & -12.2$\pm$7.5 & 26.6$\pm$1.4 & 6.5$\pm$0.4 \\
2104.7686010 & 05 Mar 2026 & -29.794 & 43 / 0.845 & 0.399 & 2407.1 & 130 & 5.08 & 81$\pm$14 & -19.3$\pm$7.9 & 17.7$\pm$1.5 & 7.1$\pm$0.4 \\
2105.7796736 & 06 Mar 2026 & -29.745 & 43 / 0.935 & 0.513 & 2407.1 & 145 & 4.40 & 95$\pm$12 & -4.0$\pm$7.1 & 15.8$\pm$1.3 & 6.2$\pm$0.4 \\
2125.7347635 & 26 Mar 2026 & -26.545 & 45 / 0.696 & 0.772 & 2407.1 & 154 & 4.18 & 136$\pm$12 & -35.9$\pm$6.9 & 22.1$\pm$1.3 & 6.4$\pm$0.4 \\
2126.7253630 & 27 Mar 2026 & -26.291 & 45 / 0.783 & 0.884 & 2407.1 & 135 & 4.86 & 83$\pm$14 & 17.4$\pm$7.6 & 22.8$\pm$1.4 & 6.5$\pm$0.4 \\
2127.7249951 & 28 Mar 2026 & -26.042 & 45 / 0.872 & 0.997 & 2407.1 & 138 & 4.72 & 93$\pm$13 & 27.1$\pm$7.3 & 15.9$\pm$1.3 & 6.2$\pm$0.4 \\
2131.7259656 & 01 Apr 2026 & -24.972 & 46 / 0.225 & 0.450 & 2407.1 & 125 & 5.36 & -11$\pm$15 & 5.2$\pm$8.2 & -34.1$\pm$1.5 & 4.5$\pm$0.4 \\
\hline
\end{tabular}
}
\tablefoot{For each visit, we list the barycentric Julian date BJD, the UT date, the BERV, the stellar rotation cycle $c$ and phase $\phi$ (computed
as indicated in Sect.~\ref{sec:obs}), the orbital phase of the transiting planet $\phi_b$, the total observing time t$_{\rm exp}$, the peak S/N in 
the spectrum (in the $H$ band) per 2.3~\kms\ pixel, the noise level
in the LSD Stokes $V$ profile $\sigma_V$, the estimated \Bl\ from LSD profiles of atomic lines (with error bars), the BERV-corrected LBL RVs 
(Sect.~\ref{sec:rvs}) and $dT$ (both with error bars), and finally the measured \pab\ EWs. } 
\label{tab:log}
\end{table*}

\section{ZDI modeling: Additional material}
\label{sec:appC}

\begin{figure*}[ht!]
\centerline{\large\bf 2024\raisebox{0.3\totalheight}{\includegraphics[scale=0.18,angle=-90]{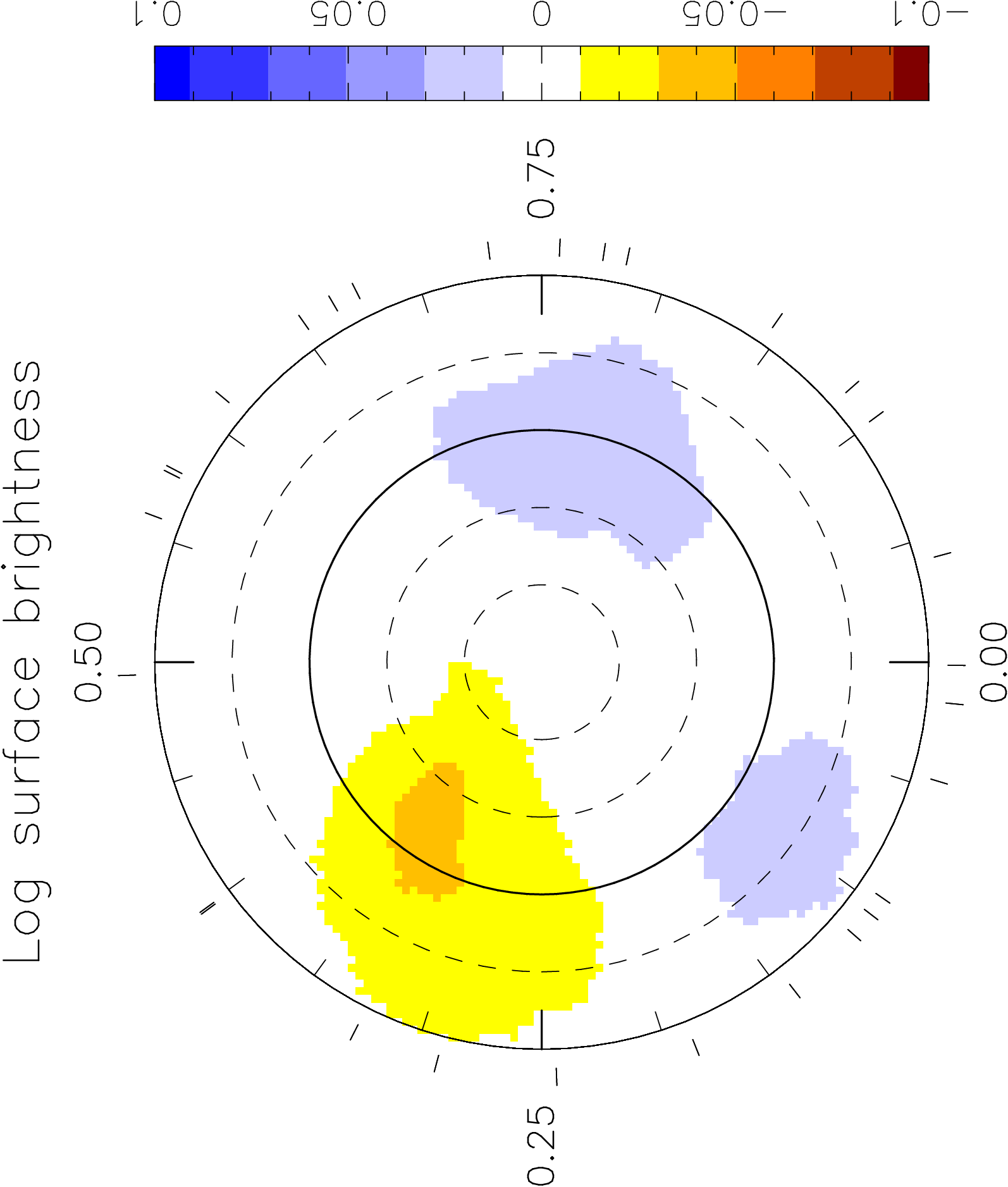}\hspace{9mm}\includegraphics[scale=0.32,angle=-90]{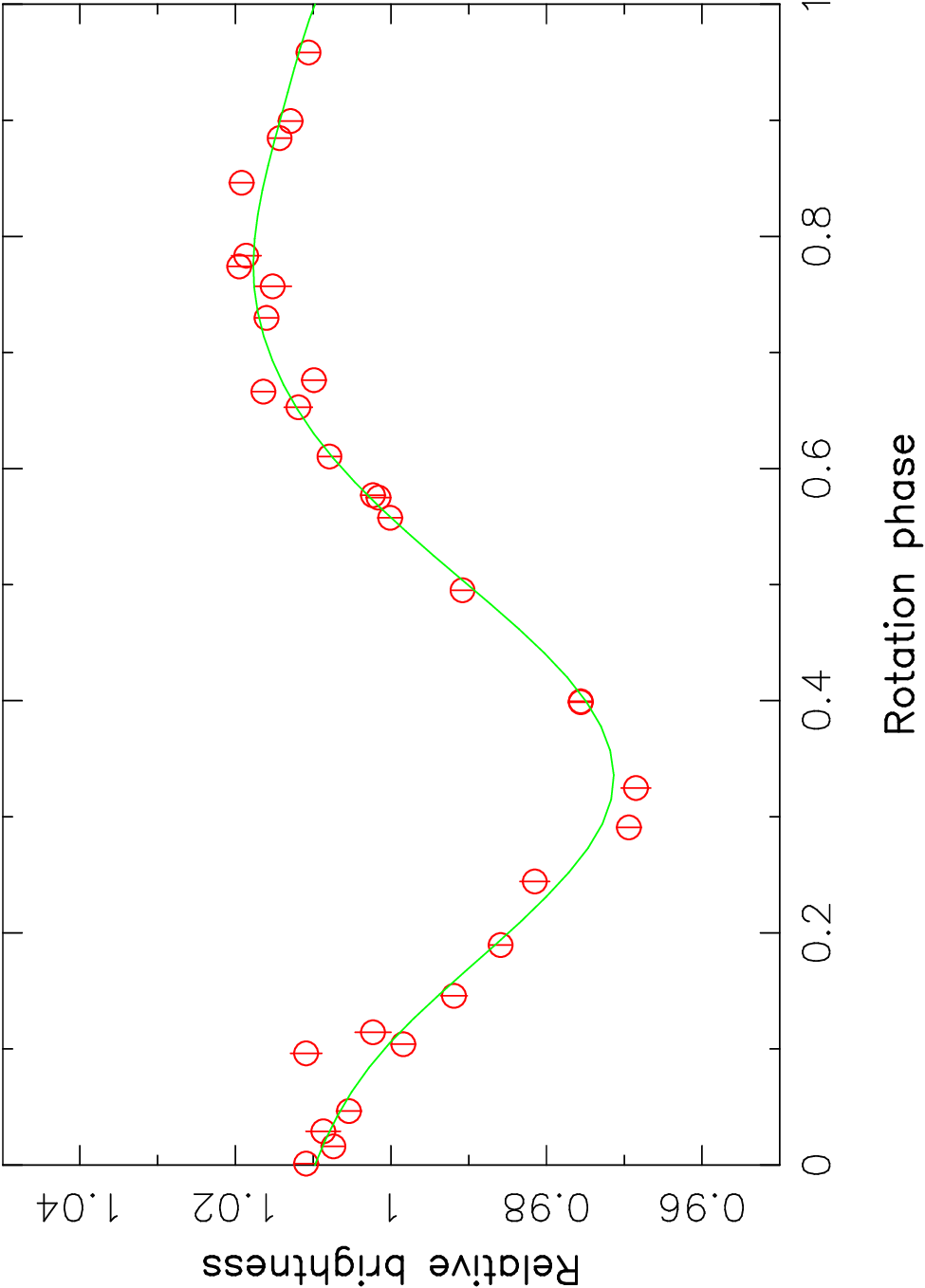}}\vspace{3mm}}
\centerline{\large\bf 2025\raisebox{0.3\totalheight}{\includegraphics[scale=0.18,angle=-90]{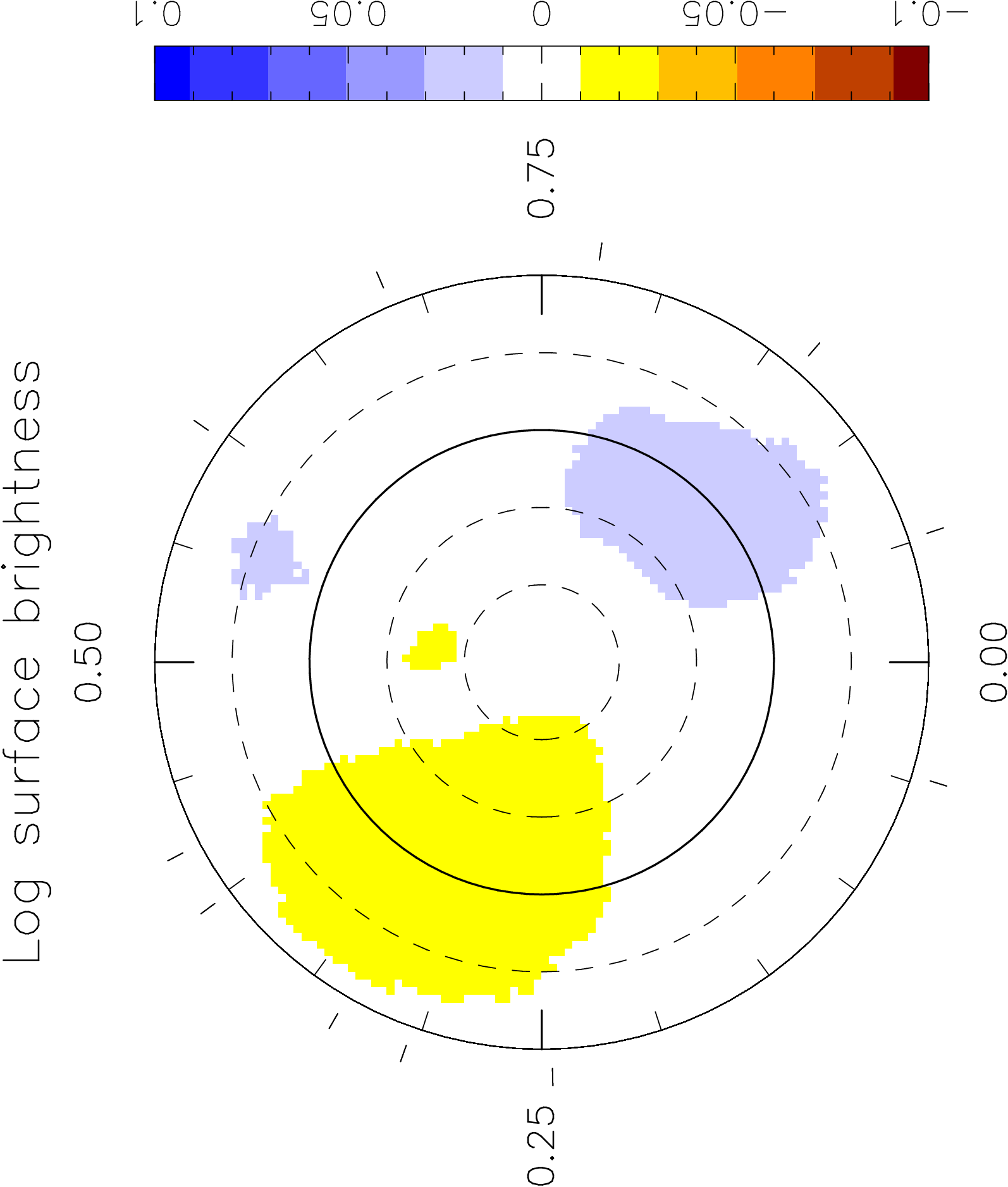}\hspace{9mm}\includegraphics[scale=0.32,angle=-90]{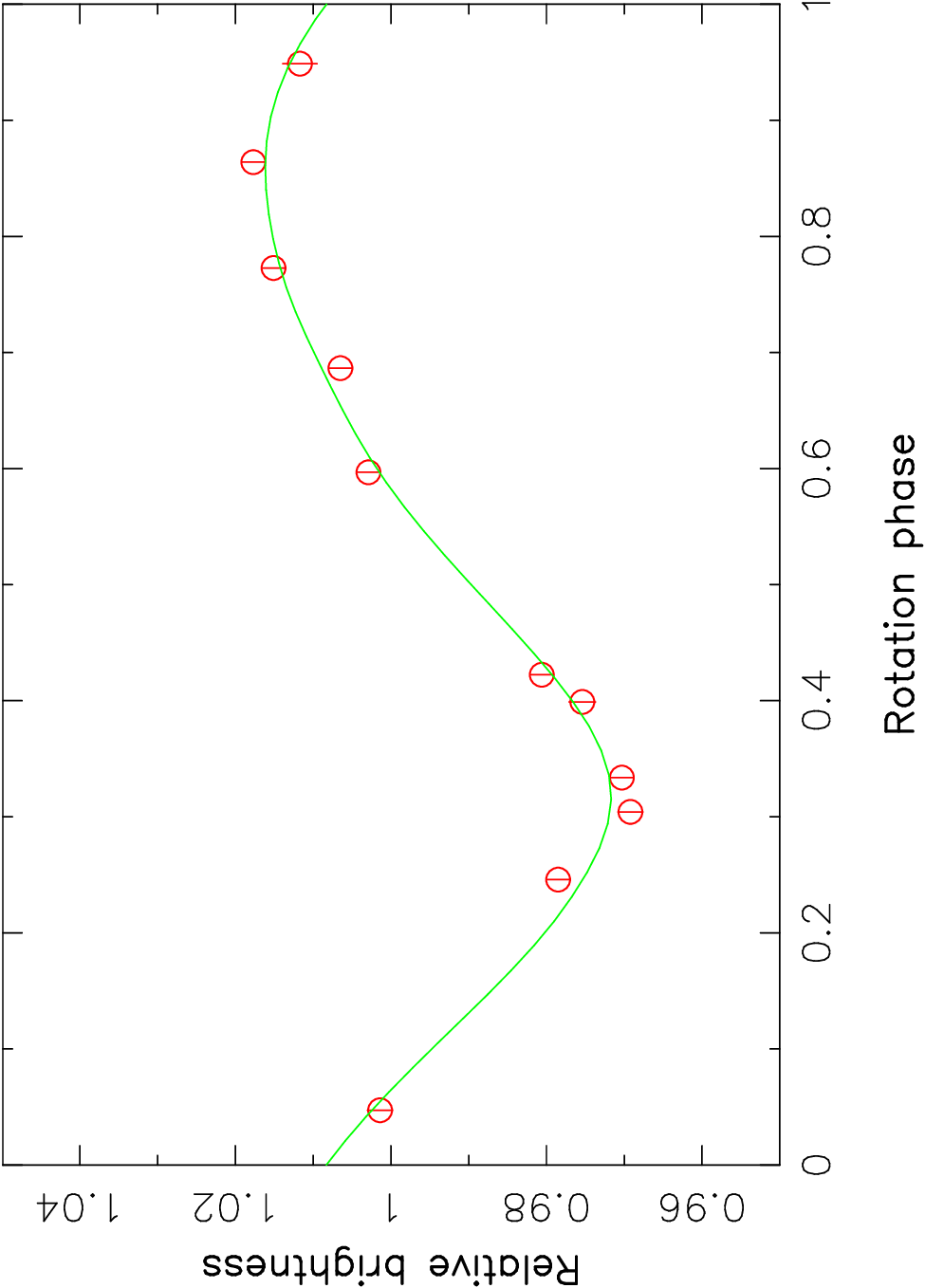}}\vspace{3mm}}
\centerline{\large\bf 2026\raisebox{0.3\totalheight}{\includegraphics[scale=0.18,angle=-90]{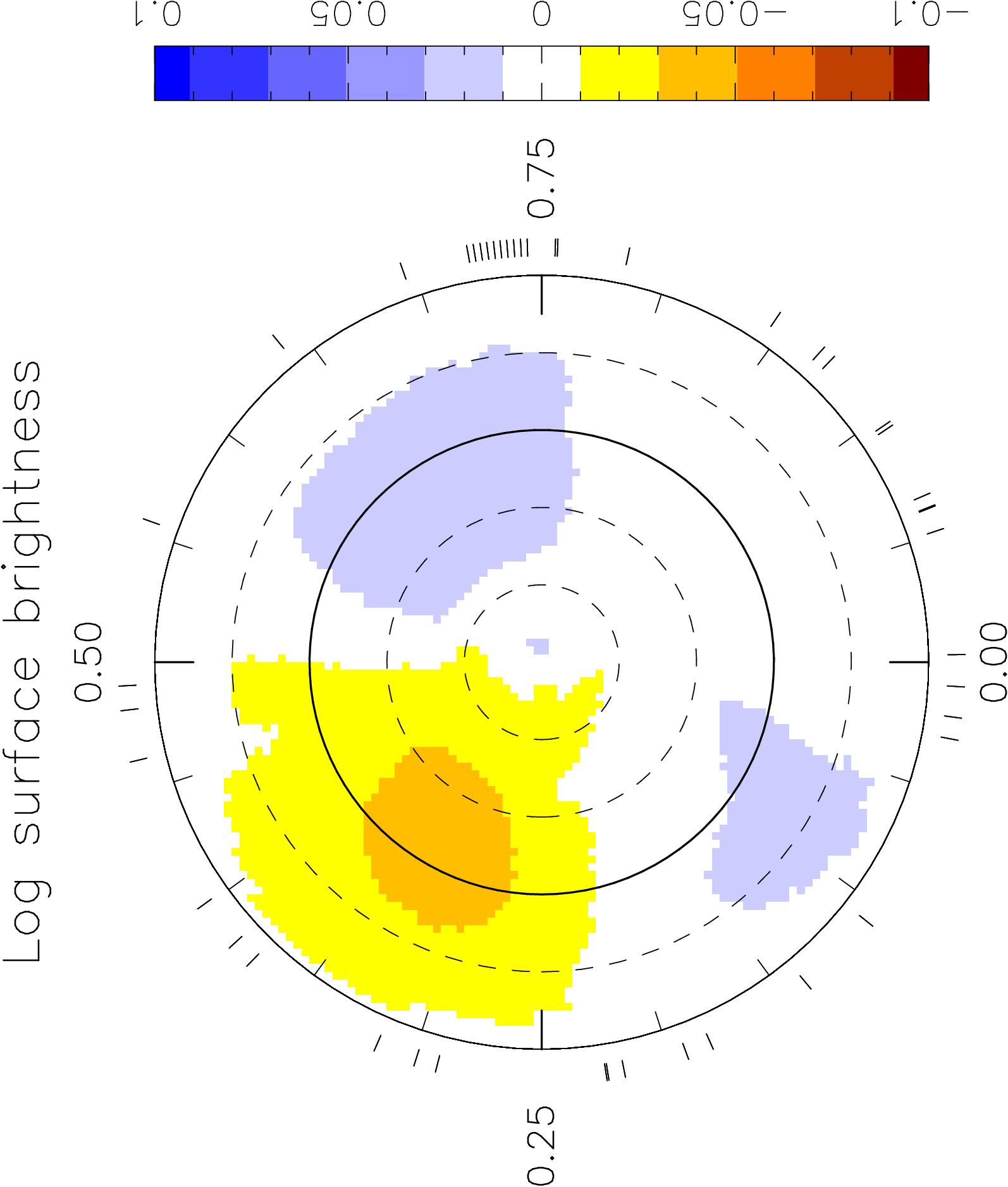}\hspace{9mm}\includegraphics[scale=0.32,angle=-90]{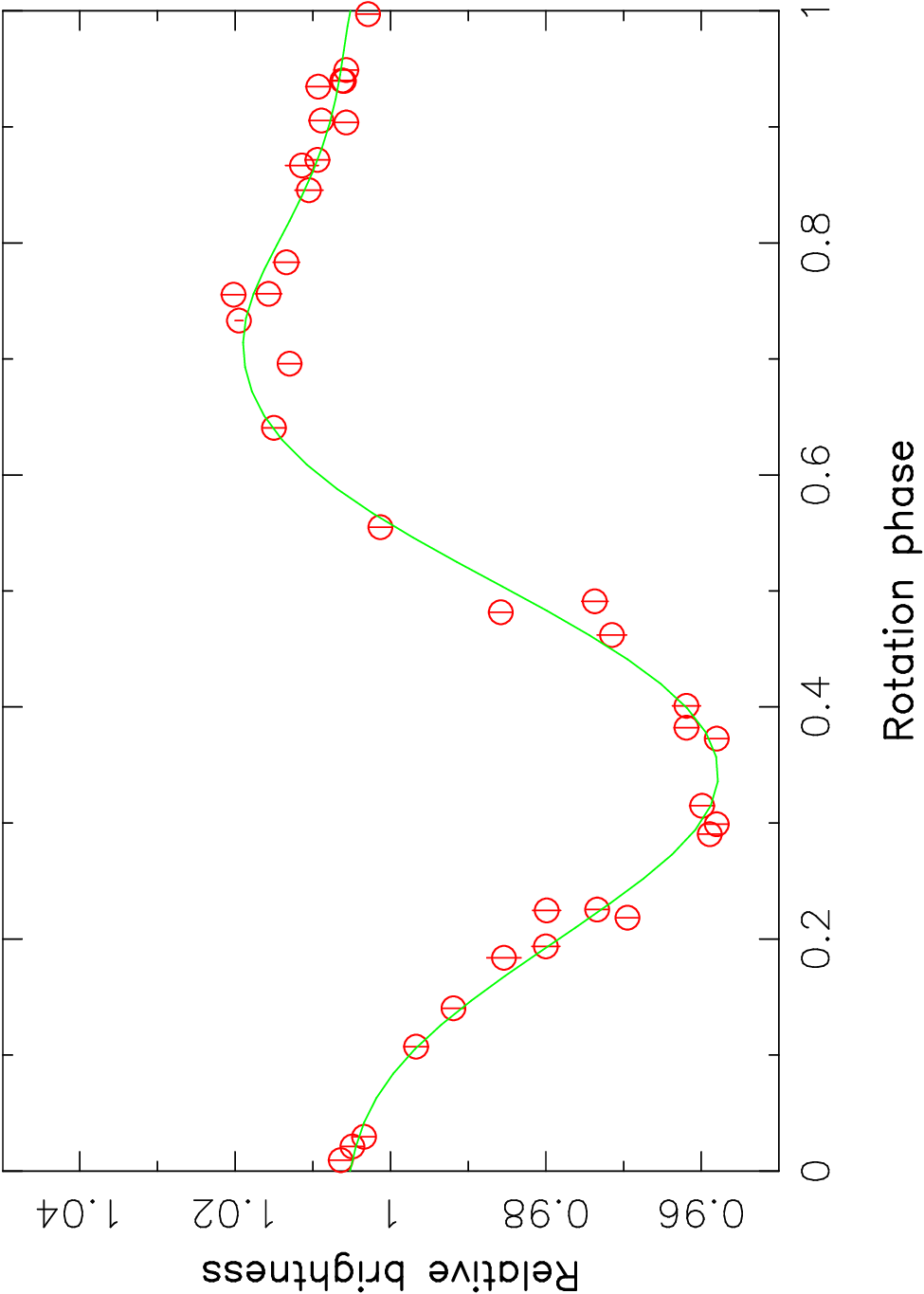}}}
\caption[]{Brightness maps (left panels) reconstructed simultaneously with the magnetic maps of Fig.~\ref{fig:map} with ZDI and photometric light curves inferred from $dT$ estimates (red circles,
right panels) with ZDI fits (green curves).  In the maps, yellow and blue depict regions darker and brighter than the quiet photosphere, respectively.  }
\label{fig:pho}
\end{figure*}

Figure~\ref{fig:pho} shows, for each epoch, the ZDI fits to the photometric curves derived from $dT$ and the brightness maps derived simultaneously with the magnetic maps of Fig.~\ref{fig:map}.

\section{RV modeling: Additional material}
\label{sec:appD}

\begin{figure*}[ht!]
\centerline{\includegraphics[scale=0.70,angle=-90]{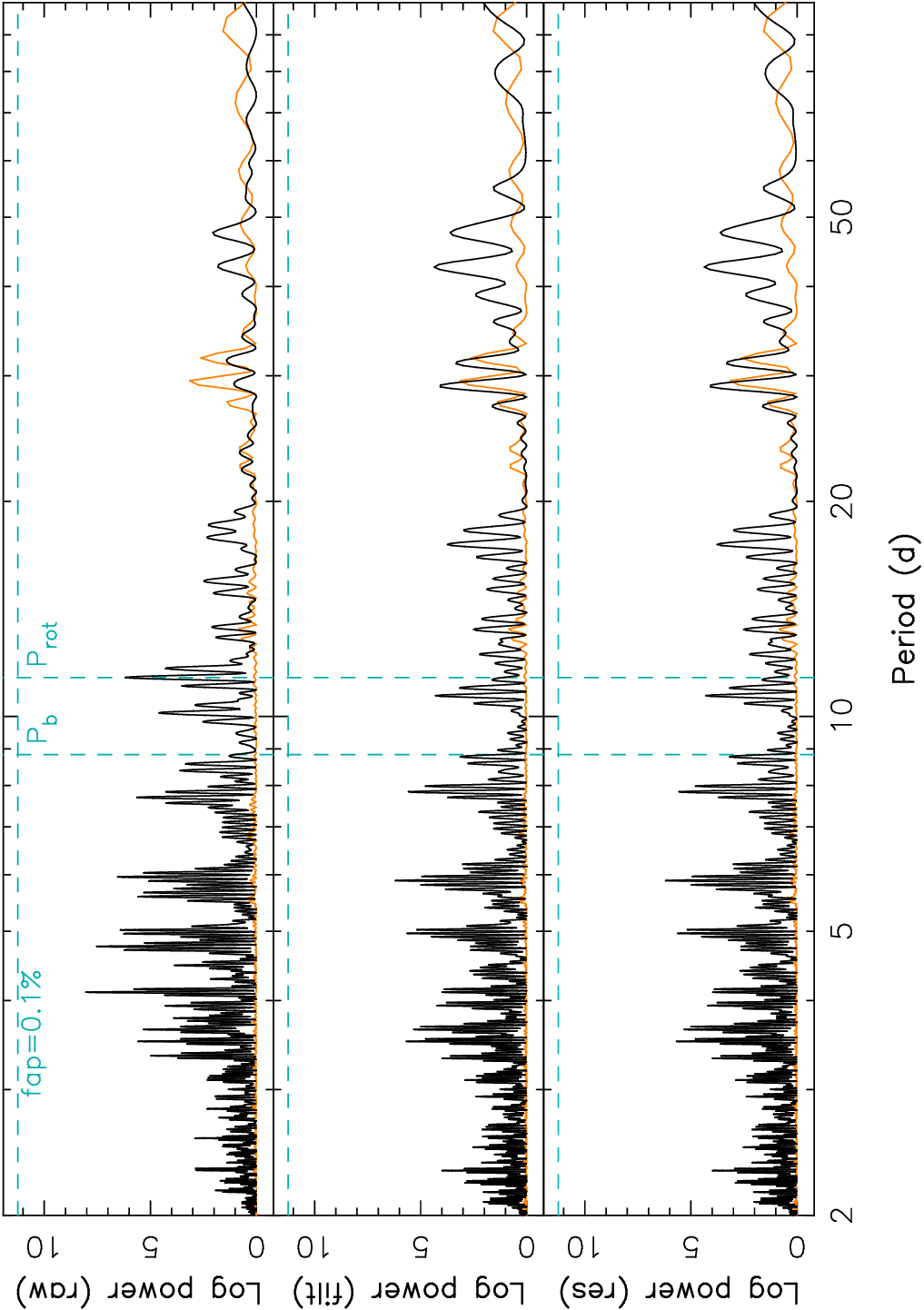}}
\caption[]{Periodogram of raw (top), filtered (middle) and residual (bottom) BERV-corrected LBL RV data following a MCMC GPR fit modeling the activity and the RV signal of the 
transiting planet (Fig.~\ref{fig:gprv}).  The vertical dashed cyan lines trace the stellar rotation and planet orbital periods and the horizontal dashed lines indicate the 0.1\% FAP level in the 
periodogram of the RV data.  The orange curve depicts the periodogram of the window function.  } 
\label{fig:per}
\end{figure*}

Figure~\ref{fig:per} shows the periodogram of the raw, filtered and residual RVs of \irstr.  
planet was subtracted.  

\section{Activity, accretion, AM evolution: Additional material}
\label{sec:appE}

\begin{figure*}[ht!]
\resizebox{0.8\textwidth}{!}{
\centerline{\hspace{-2.75mm}\includegraphics[scale=0.44,angle=-90]{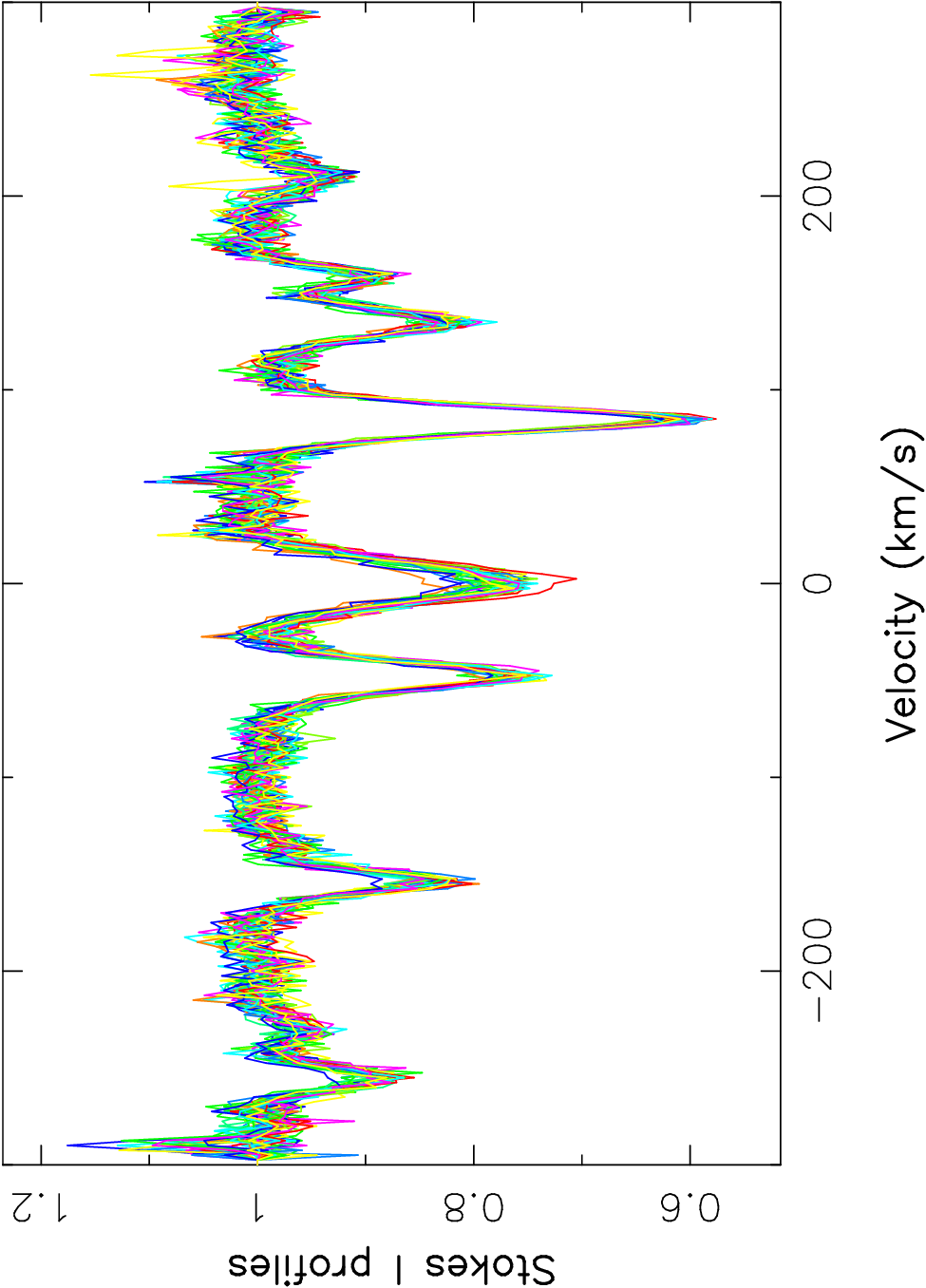}}}
\resizebox{0.8\textwidth}{!}{
\centerline{\includegraphics[scale=0.749,angle=-90]{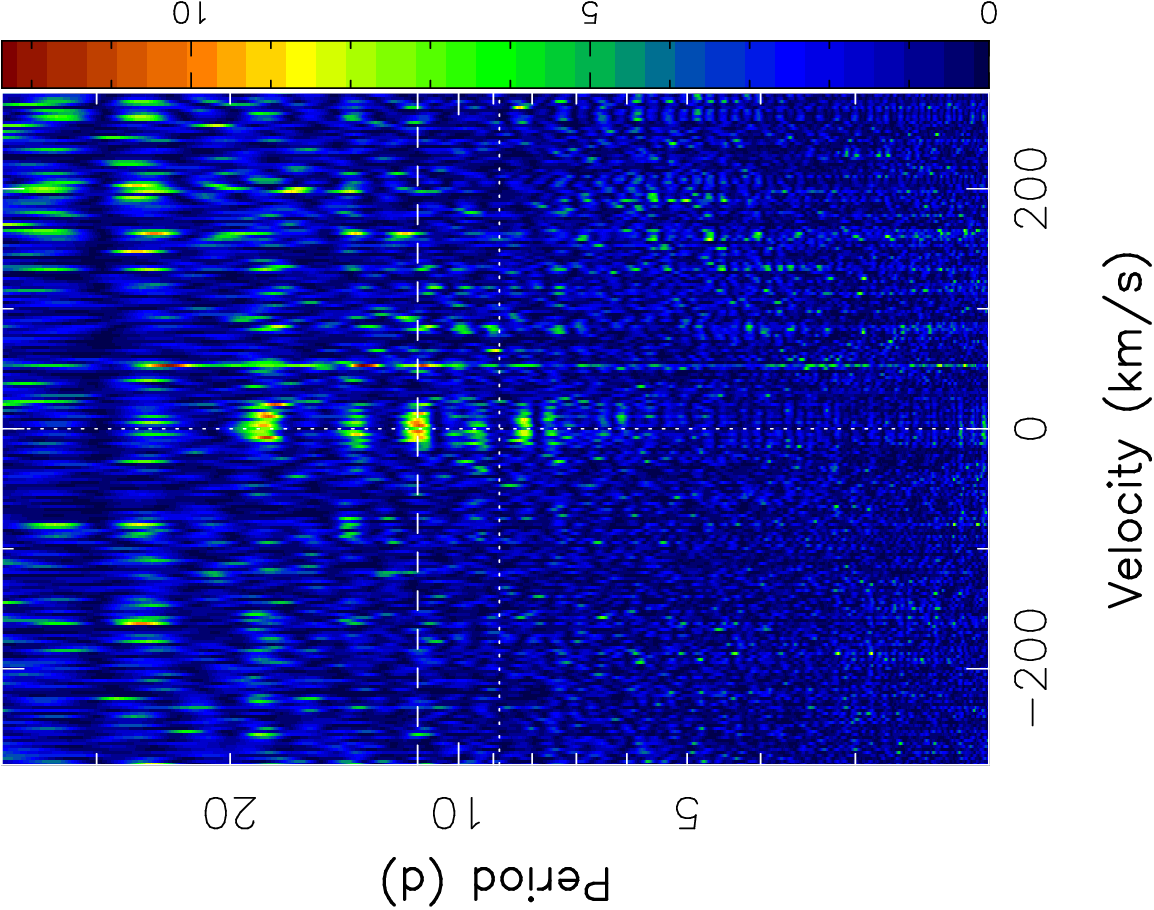}}}
\caption[]{
Stacked Stokes $I$ profiles (top plot) and 2D periodogram (bottom plot) of the \pab\ $\lambda$1282\,nm line in the stellar rest frame for season 2026.  
The horizontal dashed line traces \Prot\ and the horizontal dotted line indicates $P_b$.  The vertical dotted line depicts the stellar rest velocity.  A peak at \Prot\ 
(with 29.5~d aliases on both sides) is detected in the line core, as a likely result of non-axisymmetric chromospheric activity inducing modulation.  
The color scale traces the logarithmic power in the periodogram.  Only the main peaks (yellow to red and extending over at least several velocity bins) are likely to be significant. }
\label{fig:pab}
\end{figure*}

Figure~\ref{fig:pab} shows the stacked Stokes $I$ profiles and corresponding 2D periodogram for the \pab\ $\lambda$1282\,nm line for season 2026.   


\end{appendix}

\end{document}